# Thermally Insulating Clay-Polymer Hybrid Aerogel with Hierarchical Structural Anisotropy

*Sudeshna Sahoo[1], Ingmar Pietsch[1], Johannes Reinisch[2,3], Veronika Schon[2], Alexander Kichigin[2], Rajkumar Kolan[3], Daniel Augsburger[3], George Sarau[3], Silke Christiansen[3,4], Erdmann Spiecker[2], Benjamin Apeleo Zubiri[2], Ulrich Mansfeld[1,5,6], Qimeng Song[1], Sabine Rosenfeldt[1,5], Josef Breu[1,5,7], and Markus Retsch[1,5,6,7,8]**

Correspondence: Markus Retsch (retsch@uni-bayreuth.de)

*1 Department of Chemistry, University of Bayreuth, Universitätsstraße 30, Bayreuth, 95447, Germany*

*2 Institute of Micro- and Nanostructure Research (IMN) & Center for Nanoanalysis and Electron Microscopy (CENEM), Interdisciplinary Center for Nanostructured Films (IZNF), Friedrich-Alexander-Universität Erlangen-Nürnberg, Cauerstraße 3, Erlangen, 91058, Germany*

*3 Fraunhofer-Institute for Ceramic Technologies and Systems – Correlative Microscopy and Materials Data, Äußere Nürnberger Straße 62, Forchheim, 91301, Germany*

*4 Institute for Nanotechnology & Correlative Microscopy, Daimlerstraße 8, Forchheim, 91301, Germany*

*5 Bavarian Polymer Institute (BPI), University of Bayreuth, Universitätsstraße 30, Bayreuth, 95447, Germany*

*6 Bayreuth Institute for Macromolecular Research (BIMF), University of Bayreuth, Universitätsstraße 30, Bayreuth, 95447, Germany*

*7 Bayreuth Centre for Colloids and Interfaces (BZKG), University of Bayreuth, Universitätsstraße 30, Bayreuth, 95447, Germany*

*8 Bavarian Center for Battery Technology (BayBatt), Bayreuth, 95448, Germany*

Keywords: (aerogel, freeze-cast, thermal insulation, layered materials, structural anisotropy)

# ABSTRACT

Thermal insulation materials play an important role in reducing global energy consumption, yet further improving their insulating performance while maintaining structural integrity remains challenging. Here, we report hybrid clay-polymer aerogels prepared by directional freeze-casting of nematic dispersions containing synthetic hectorite nanosheets and intercalated polymers. Structural characterisation across multiple length scales revealed a hierarchical architecture in which anisotropic lamellar pore networks coexist with nanoscale layered hectorite-polymer assemblies. Despite this pronounced structural anisotropy, the aerogels exhibit only moderate thermal anisotropy and achieve thermal conductivities as low as 18 ± 2 $mWm^{-1}K^{-1}$ at porosities exceeding 98%. This exceptional insulation performance is associated with ultrathin pore walls, predominantly below 20 nm, and finely structured pore networks, which collectively impede heat transport through the solid and gas phases in both directions parallel and perpendicular to the freezing direction. The integration of polymer-intercalated hectorite nanosheets into aerogel frameworks opens a promising avenue for developing highly porous materials with ultralow and nearly isotropic thermal conductivity.

# INTRODUCTION

The development of high-performance thermal insulation materials is central to improving energy efficiency in buildings, industrial processes, and thermal management systems. Advances in materials processing and structural engineering have enabled the fabrication of highly efficient thermal insulation materials, including expanded polystyrene, polyurethane foams, and fiberglass, which are widely applied in building insulation applications.[1] However, further improvements in thermal insulation performance remain challenging within these established material systems.[2, 3] Aerogels provide an alternative approach to thermal insulation through their highly porous, interconnected solid networks.[4-6] Their characteristic nanoscale pore structures can suppress gas-phase heat conduction by restricting molecular transport, while their low solid volume fractions and finely interconnected frameworks minimize heat transfer through the solid phase. In sufficiently fine-pored structures, these effects can reduce the effective thermal conductivity below that of air, offering opportunities to achieve ultrainsulation performance. Despite their excellent thermal insulation performance, the limited mechanical robustness of aerogels remains a major challenge, restricting their practical application.[7]

A promising strategy to address these challenges is to integrate two-dimensional (2D) building blocks, such as reduced graphene oxide (rGO),[8, 9] hexagonal boron nitride (hBN),[10, 11] and MXenes,[12, 13] into polymer aerogel frameworks. These nanosheets have been explored not only as reinforcing components to improve the mechanical integrity of the porous network, but also as a means of introducing abundant polymer–nanosheet interfaces.[14, 15] The associated interfacial thermal resistance can impede heat transport through the solid framework, thereby reducing its effective thermal conductivity. In particular, intercalating polymers within 2D nanosheet assemblies offers a means of constructing hybrid frameworks that combine the complementary properties of both constituents. Polymer-based aerogels generally offer flexibility, toughness, and facile functionalisation, whereas 2D building blocks can provide enhanced thermal and mechanical stability.[16-18] The resulting polymer/2D nanosheet composite aerogels can therefore mitigate some of the limitations of their individual constituents, including moisture sensitivity and limited mechanical robustness, while retaining low density and high porosity.[7, 19]

Freeze-casting provides a versatile route for fabricating such composite aerogels with hierarchical porous architectures.[20, 21] By controlling the freezing conditions and the characteristics of the dispersed building blocks, freeze-casting enables the design of porous architectures across multiple length scales. However, a characteristic consequence of directional ice growth is the formation of aligned lamellar pores and correspondingly anisotropic solid frameworks. This structural anisotropy can lead to markedly different thermal conductivities parallel and perpendicular to the freezing direction.[10, 22] Although directional heat transport may be beneficial in applications requiring preferential thermal insulation, it can also impose constraints on material orientation and integration, particularly when effective insulation is required irrespective of the direction of heat flow. Achieving low thermal conductivity while controlling the influence of structural anisotropy therefore represents an important consideration in the design of freeze-cast aerogels.[12]

As a two-dimensional (2D) smectite clay mineral, hectorite is an attractive building block for functional materials owing to its high aspect ratio, facile delamination, cation-exchange capacity, and tunable surface chemistry.[23, 24] These properties facilitate the formation of well-organized nanosheet assemblies and their integration into polymer matrices, enabling the development of hybrid materials with tailored structural and functional properties.[25, 26] In particular, polymer intercalation within hectorite nanosheet assemblies provides a means of combining the structural characteristics of the inorganic layers with the processability and mechanical properties of polymers. Such hybridisation can yield highly ordered, mechanically reinforced structures while modifying their barrier properties.[27] The combination of polymer matrices and high-aspect-ratio hectorite nanosheets therefore offers an interesting approach to designing robust, highly porous aerogel frameworks. Moreover, the extensive polymer-hectorite interfaces may introduce additional thermal resistance within the solid framework, potentially reducing heat transfer through the solid phase.

In this work, we introduce a polymer-intercalated hectorite-based hybrid aerogel exhibiting exceptional thermal insulation performance. By combining nematic suspensions of synthetic hectorite nanosheets with intercalated polymers, we create a hierarchical porous structure through directional freeze-casting, comprising macroporous domains and densely organised, layered hybrid walls. The polymer-intercalated nanosheets further form hybrid Bragg-stack-like assemblies within the solid framework. Structural characterisation reveals the organisation of this hybrid architecture across multiple length scales. Despite the anisotropy of the porous structure, the resulting aerogel exhibits ultralow and highly isotropic thermal conductivity in both parallel and perpendicular directions, facilitated by the interconnected framework of bridges and branches extending from the main layered walls. These findings demonstrate the potential of polymer-intercalated hectorite architectures for highly efficient thermal insulation.

# EXPERIMENTAL SECTION

## Materials

The synthetic clay sodium fluorohectorite (Hec, $[Na_{0.5}]^{inter}[Mg_{2.5}Li_{0.5}]^{oct}[Si_4]_{tet}O_{10}F_2$) was obtained by melt synthesis followed by long-term annealing, according to an established procedure.[28, 29] Polyvinylpyrrolidone (PVP; $Mw$ = 40,000 g $mol^{-1}$) and polyethylene glycol (PEG; Mw = 1,500 g $mol^{-1}$) were purchased from Sigma-Aldrich. Ultrapure water from a Milli-Q purification system was used.

## Aerogel sample preparation

Synthetic hectorite was dispersed in Milli-Q water to prepare a 3.5 wt% aqueous nematic suspension and homogenized using an overhead shaker for at least two days. Aqueous PVP and PEG solutions of same concentration were prepared by stirring at approximately 50℃ and at room temperature, respectively. The polymer solutions were added to the hectorite suspension at the desired weight ratios and mixed for at least two days in the overhead shaker. The lower concentration dispersions were prepared by dilution with Millipore water. The dispersions were poured into a cylindrical open-end polymer mould placed on a liquid nitrogen-cooled copper rod (-196℃) for unidirectional freeze-casting. The frozen samples were subsequently transferred to a freeze dryer and lyophilized for more than 48 h yielding aerogels.

## Characterization Techniques

### *Scanning electron microscopy (SEM)*

SEM was employed to examine the spatial architecture of the material network in cross-sections parallel and perpendicular to the freezing direction, respectively. Prior to SEM imaging, the aerogel monoliths were deliberately fractured along the vertical and horizontal planes. To prevent any plastic deformation or collapse of the highly porous network during sample preparation, the fracture surfaces were generated cryogenically in liquid nitrogen. The samples were subsequently sputter-coated with a 2.0-3.0 nm platinum layer by a Cressington Platinum Sputter Coater 208HR equipped with a quartz crystal microbalance thickness controller (MTM-20). SEM images were acquired by the Zeiss LEO 1530 and Ultra plus scanning electron microscopes (Gemini, Germany) equipped with a field-emission cathode, a secondary electron (SE2) detector, and an Inlens detector. Measurements were performed at 3 kV operating voltage and 3.8-7.1 mm working distance. Image analysis of the fracture cross-sections was performed in FIJI (ImageJ) using the *OrientationJ* plugin based on the gradient structure tensor.

### *Transmission electron microscopy (TEM)*

TEM measurements were performed on a JEM 2200FS (JEOL, Japan) operating at 200 kV. Images were recorded with a CMOS OneView camera (Gatan, US) and Digital Micrograph (version 3.62). For sample preparation, the aerogel samples were ground and placed on a lacey carbon Cu grid (EMS, US). The samples were imaged at room temperature in zero-loss bright-field mode using an in-column energy omega filter.

### *X-ray micro- and nano-computed tomography (µCT and nano-CT)*

The three-dimensional pore structure of a Hec-PVP-60/40 aerogel (2.5 wt%) was imaged by laboratory µCT (ZEISS Xradia Versa 620; 40× objective, 40 kV, 3 W, 1201 projections over 360°, voxel size 0.142 µm) and by laboratory nano-CT (ZEISS Xradia 810 Ultra; rotating Cr anode, 5.4 keV, Zernike phase contrast, large-field-of-view mode, 901 projections over 180°, voxel size 63.7 nm). Both specimens were taken from the same monolith, cooled in liquid nitrogen and cut with a razor blade. The µCT data were reconstructed by filtered back-projection (Feldkamp–Davis–Kress algorithm) and the nano-CT data by the simultaneous iterative reconstruction technique (SIRT, 100 iterations). In both data sets, the pore walls were segmented with a median filter and a global grey-value threshold, and the open pore size was determined as the volume-weighted Local Augment diameter in the interior of the specimen (µCT: volume of interest of $57 \times 67 \times 96$ $µm^3$; nano-CT: region at least 6 µm below the fragment surface). The spatial resolution was determined from the full width at half maximum (FWHM) of the mean grey-value profile across the pore walls. More detailed information on sample preparation for tomography, data acquisition parameters, 3D reconstruction, segmentation, and pore size and spatial resolution determination can be found in the Supporting Information.

### *X-ray diffraction (XRD)*

XRD was performed in Bragg-Brentano geometry on an Empyrean diffractometer (*Malvern Panalytical B.V.*) using a Cu $K_\alpha$ radiation source ($\lambda$ = 1.54 Å). Aerogels were mechanically compressed into flat thin films before measurement.

### *Small-angle X-ray scattering (SAXS)*

SAXS measurements of the aerogels were performed using a Double Ganesha AIR system (*Xenocs Xeuss 3.0*) equipped with a rotating Cu-anode X-ray source (*MicroMax 007HF* by *Rigaku Corporation;* $\lambda$ = 1.54 Å) and position-sensitive *Pilatus* 300 K detector from (*Dectris Ltd*). Measurements were conducted at different detector positions to cover the required scattering vector ($q$) ranges. To avoid potential artifacts arising from sample sectioning, intact aerogel monoliths were analyzed at their center, with the incident beam oriented both parallel and perpendicular to the freezing direction.The sample centre was used as the reference point for the $q$-calibration.

### *Density calculation*

The bulk density of the aerogels ($\rho$) was calculated by the gravimetric-geometric method. The mass of the aerogels was measured using a microbalance, and the bulk volume was determined from the dimensions of the freeze-casting mould, which corresponded to the volume of the precursor dispersion introduced into the mould. The specific heat capacity ($C_p$) values were obtained from the literature.[25, 26] Further details are provided in Table S1.

### *Modified transient plane source (MTPS)*

The thermal conductivity along the freezing direction was measured using a modified transient plane source (MTPS) technique (C-Therm Trident). The MTPS sensor consists of a spiral heating element that applies a transient current pulse to the sample while simultaneously monitoring the temperature gradient over time. From the effusivity determined by the sensor response, the thermal conductivity of the sample is calculated. To ensure good thermal contact between the aerogel and the sensor, a compressive force of 1-2 N was applied to the top surface of the aerogel using a force gauge (Model M4-2, Mark-10), corresponding to an equivalent mass of approximately 100-200 g. Prior to sample measurements, a manufacturer-provided expanded polystyrene (EPS) reference sample was tested for instrument verification.

### *Light flash analysis (LFA)*

The thermal transport across the freezing direction was investigated using a Netzsch LFA 467 HyperFlash. A xenon flash lamp heats the front surface of the sample, while an InSb IR detector monitors the temperature evolution on the rear surface. The detector signal was fitted using penetration model in Proteus analysis software to determine the thermal diffusivity ($\alpha$). For the measurements, aerogel samples were cut to a thickness of 2-3 mm in the desired orientation using an ultrasonic cutter. Sample thicknesses were determined using a 3D confocal laser scanning microscope (LEXT OLS5000, Olympus). To prevent transmission of the source pulse through the porous structure, both sample surfaces were coated with a 100-200 nm Au layer deposited on a 3 nm chromium adhesion layer via thermal evaporation. Subsequently, a 10-20 nm carbon coating was applied using a Leica ACE600 Sputter coater to enhance infrared absorption and emission. The penetration depth of the Au coating into the aerogel structure was evaluated by Energy-Dispersive X-ray Spectroscopy (EDS) (Figure S13). Thermal diffusivity ($\alpha$) measurements were conducted at 20 °C under nitrogen, vacuum ($< 10^{-3}$ mbar), and helium atmospheres. The thermal conductivity ($k$) from LFA measurements was calculated using the following equation[30]:

$$k = \alpha \cdot \rho \cdot C_p$$

# RESULTS AND DISCUSSION

## Preparation of hectorite-polymer aerogels

Unidirectional freeze-cast aerogels were prepared from synthetic hectorite (Hec) and either polyvinylpyrrolidone (PVP) or polyethylene glycol (PEG) as solid constituents (Figure 1a). The precursor hectorite and polymer stock solutions were prepared separately. Upon immersion in water, the pristine sodium fluorohectorite undergoes repulsive osmotic swelling and delaminates into individual nanosheets of approximately 1 nm thickness. Owing to their large aspect ratio of 20,000 and electrostatic repulsion, the nanosheets form a nematic liquid-crystalline dispersion. Upon mixing the hectorite suspension with aqueous polymer solutions in defined proportions, the polymers readily diffuse into the space between the 1 nm thick delaminated hectorite nanosheets, yielding a homogeneous nematic dispersion.[25, 26] Directional freezing was induced using a liquid-nitrogen-cooled copper rod, initiating unidirectional ice crystal growth throughout the dispersion (Figure 1b). Subsequent sublimation of the ice phase via freeze-drying transformed the frozen dispersions into highly porous aerogels.[31]This approach can be applied to various Hec-polymer combinations. In previous studies, we identified the required Hec-polymer weight fractions to yield highly ordered Bragg stacks upon spray coating.[25, 26] Therefore, we investigate aerogels comprising Hec-1PEG, Hec-2PEG, Hec-PVP-50/50 and Hec-PVP-60/40, together with a pure hectorite reference aerogel. The composition of each aerogel system is summarized in Table S2. In the sample nomenclature, the PEG-based systems are designated according to the number of intercalated polymer layers, whereas the PVP-based systems are identified by their hectorite-to-polymer weight ratios. These compositions were selected because they exhibit comparatively low stacking disorder and interstratification, together with pronounced higher-order basal reflections, indicating well-defined hybrid Bragg stacks. All aerogels were cylindrical, with a diameter of approximately 2.1 cm and a height of approximately 0.7 cm. The porosity and bulk density of the aerogels are strongly influenced by the solid content of the precursor dispersion (Figure S1). Decreasing the precursor concentration from 3.5 to 1.5 wt% increased the calculated initial porosity up to 99% and reduced the bulk density of the aerogels from 35 to 15 mg $cm^{-3}$.

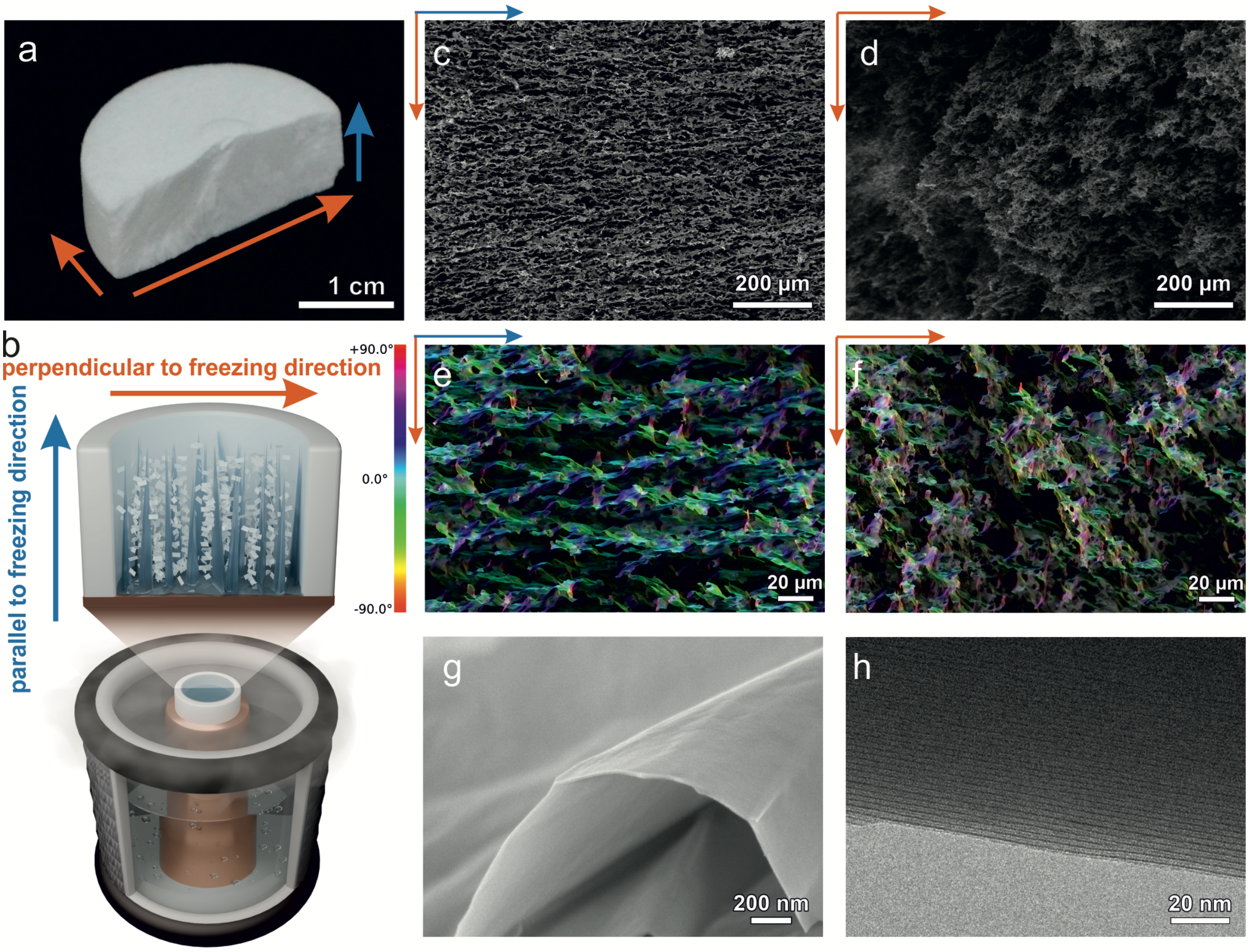

**Figure 1.** a) Photograph of a Hec-PVP-60/40 aerogel at 2.5 wt% solid content with cross-sectional cut showing directions respective to freezing. b) Schematic illustration of the freeze-casting process. c, e) and d, f) Cross-sectional SEM images of the aerogel acquired parallel and perpendicular to the freezing direction, respectively, revealing the anisotropic pore architecture. g) High-magnification SEM image of a pore wall. h) Hybrid Bragg stack from HRTEM imaging.

## Micro- and nanoscale structural characterization of hectorite-polymer aerogels

The freeze-casting set-up induced unidirectional ice crystal growth, that resulted in the formation of structurally anisotropic aerogels.[31] This structural anisotropy is evident in the cross-sectional SEM images acquired parallel and perpendicular to the freezing direction (Figure 1c/e and 1d/f, and S1). Well-defined lamellar pore walls with an abundance of bridges and interconnected macropores extend over long length scales parallel to the freezing direction. In contrast, the microstructure appears considerably more isotropic perpendicular to the freezing direction, with a less regularly defined pore architecture. Measurements of the freestanding pore wall segments (Figure 1g) were only sporadically possible, yielding thicknesses ranging from 6 to 24 nm (Figure S2). Furthermore, high-resolution TEM measurement (Figure 1h) shows a cross-section along the pore wall and indicates that the Hec-polymer composite arranges in a highly regular and periodic fashion parallel to the freezing direction.

To quantitatively assess the structural orientation of the pore walls, SEM images were analysed using the OrientationJ plugin in FIJI based on the gradient structure tensor.[32] The resulting colour-coded orientation maps and orientation distributions are superimposed on the SEM image in Figure 1e, 1f, and S3. The fracture plane parallel to the freezing direction exhibits a visually homogeneous lamellar architecture with a preferential alignment of the pore walls along the freezing direction indicated by the uniform green-blue coloration. The subtle colour variations reflect local deviations and undulations in the pore-wall orientation. This anisotropic porous structure is consistent between the four different aerogel types under investigation here, which all feature a Gaussian orientation distribution (Figure S3). In contrast, when cutting the aerogel perpendicular to the freezing direction, the pores demonstrate a more random orientation indicated by the blue, green and magenta false-color superposition (Figure 1f). The orientation analysis, therefore, confirms that directional freeze-casting produces pronounced structural anisotropy, with high orientational order parallel to the freezing direction and substantially lower orientational order in the perpendicular direction. One also has to keep in mind that breaking and cutting the aerogel to expose the surface for SEM analysis can also introduce artifacts in the pore alignment.

To complement the two-dimensional SEM cross-sections, the pore architecture of the 2.5 wt% aerogel was imaged in three dimensions by laboratory micro-X-ray computed tomography (µCT) and nano-X-ray computed tomography (nano-CT) (Figure 2). Although the pore walls are only 6-24 nm thick (Figure S2), they are clearly visible in the µCT reconstruction as bright, sheet-like features (Figure 2a). Since the walls occupy just a small fraction of a voxel, they are imaged through partial volume effects, most likely enhanced by propagation-based and Zernike phase contrast at the wall edges.[33-36] In the reconstructions, the walls therefore appear with the width of the line-spread function of the respective measurement (Figures S4 and S5): the FWHM of the mean wall profile is 0.96 µm for µCT and 274 nm for nano-CT, i.e. nano-CT images the walls 3.5 times more sharply. µCT and nano-CT therefore capture the arrangement and approximate spacing of the walls, but not their true thickness. In the µCT slices parallel to the freezing direction (XZ, YZ; Figure 2a), the walls form elongated lamellae connected by numerous bridges, as in the 3D rendering (Figure 2b, S6). In the XZ slice, they run approximately along the freezing direction, whereas in the YZ slice they appear inclined, probably due to a slight tilt of the small, hand-cut specimen around the X axis. Because the walls are below the resolution limit, they appear as fragments rather than continuous lamellae in a single slice. In contrast, the XY slice perpendicular to the freezing direction shows a cellular network without a preferred in-plane direction. This is consistent with the SEM orientation analysis (Figure 1e, f) and with the rotational symmetry about the freezing axis observed by SAXS (Figure 3a), and it visualizes the interconnected pore architecture of the aerogel in 3D. Nano-CT of a fragment of the same specimen, recorded at a 2.2-fold smaller voxel size, shows the walls as thin, wrinkled and continuous sheets that form a cellular network of polygonal cells a few micrometres across (Figure 2c, and Figure S7).

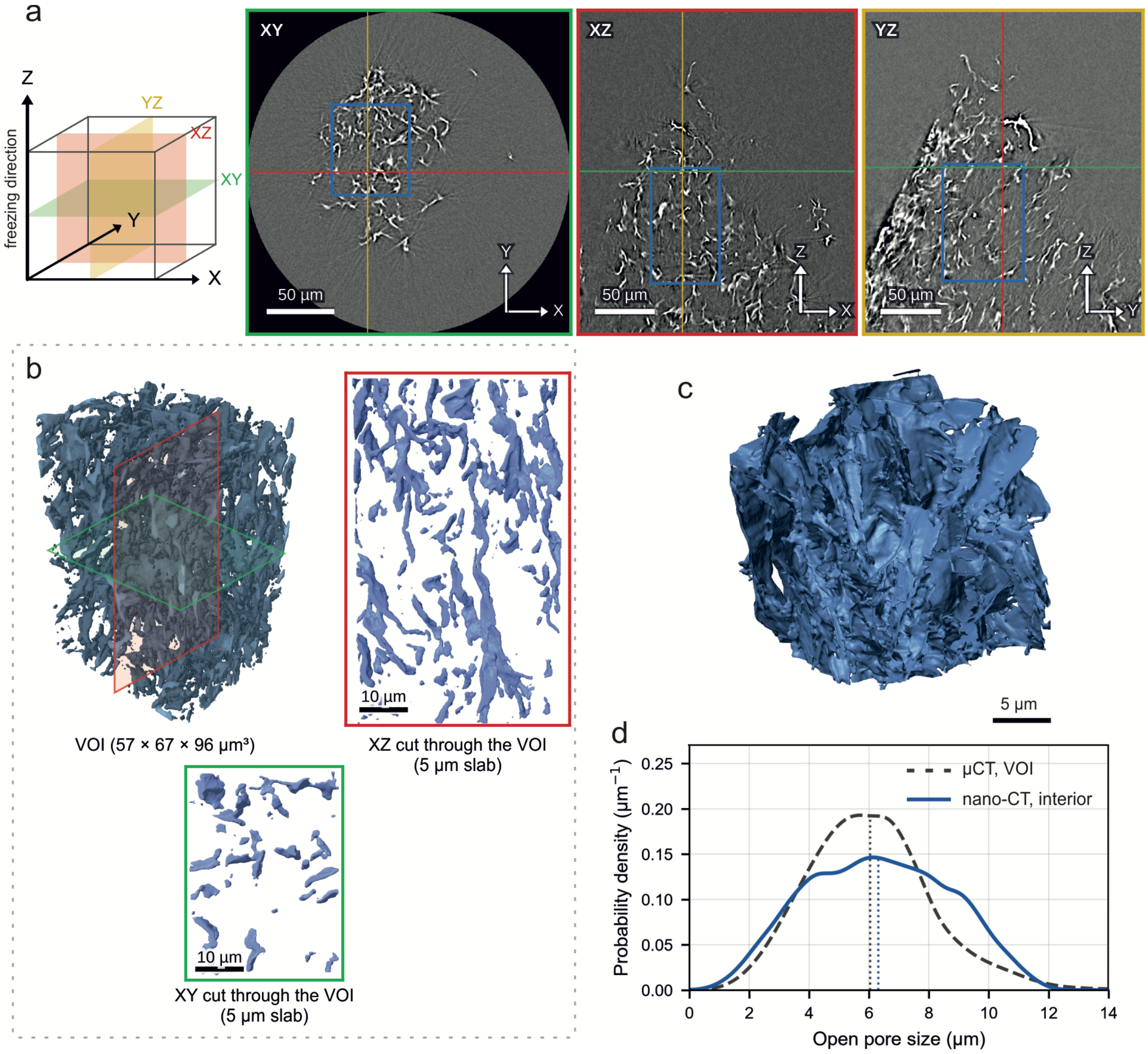

**Figure 2**. X-ray tomography of the freeze-cast Hec-PVP-60/40 aerogel (2.5 wt%). a) µCT: schematic of the sample coordinate system with the three slice planes (left; Z = freezing direction) and orthogonal virtual slices XY (perpendicular to the freezing direction), XZ and YZ (parallel to the freezing direction) through the full volume. Frame colours indicate the slice orientation, thin lines mark the positions of the other two planes, and the blue box marks the VOI. The denser region on the left of the YZ slice is the cut surface, which was compacted during sample preparation. b) µCT (ZEISS Xradia Versa 620, 40× objective, voxel size 0.142 µm): 3D renderings of the segmented pore walls of the volume of interest (VOI, 57 × 67 × 96 $µm^3$) used for the quantitative analysis, and 5 µm thick slabs through the VOI in the XZ (red) and XY (green) planes, whose positions are marked in the VOI rendering; Z corresponds to the freezing direction. c) Nano-CT of a fragment of the same specimen (ZEISS Xradia 810 Ultra, Zernike phase contrast, voxel size 63.7 nm): 3D rendering of the segmented pore walls of a 20 µm cube from the interior of the fragment. d) Open pore size (Local Augment diameter) of the µCT VOI and of the nano-CT interior (≥ 6 µm below the fragment surface); the values are summarised in Table S4. The curves represent volume-weighted probability densities after Gaussian smoothing, and dotted lines indicate the mean values.

The apparent porosity is 90.6 % for the µCT volume of interest (VOI, a box of 57 × 67 × 96 $µm^3$ in the interior of the specimen) and 85.8 % for the interior of the nano-CT fragment (≥ 6 µm below its surface; Table S4). Both values are clearly below the porosity of 98.6 % obtained from the bulk density (Table S1). This is expected, because the sub-resolution walls are broadened in the reconstruction. The apparent porosity therefore depends on the resolution and on where the segmentation places the wall boundaries, and it is not a material property. The apparent porosity of the nano-CT interior depends on the threshold (84-87 % for thresholds between 20 % and 30 % of the wall maximum). The remaining difference to µCT is consistent with the lower resolution of µCT, at which the walls are captured only partly, as fragments (see above), and with the about 90 times smaller volume of the nano-CT interior. Near the fragment surface, the apparent porosity is lower because the walls were compacted during preparation (Figure S5c). Nevertheless, comparable pore sizes could be identified by both techniques (Figure 2d). Nano-CT gives a mean pore size of 6.3 µm for the interior of the fragment (3.2-9.5 µm, 80 % of the pore volume; Table S4), which is close to the µCT VOI (6.0 µm; difference of about 5 %). The acquisition, reconstruction and analysis of both data sets are described in the Supporting Information (Table S3, Figures S4-S7).

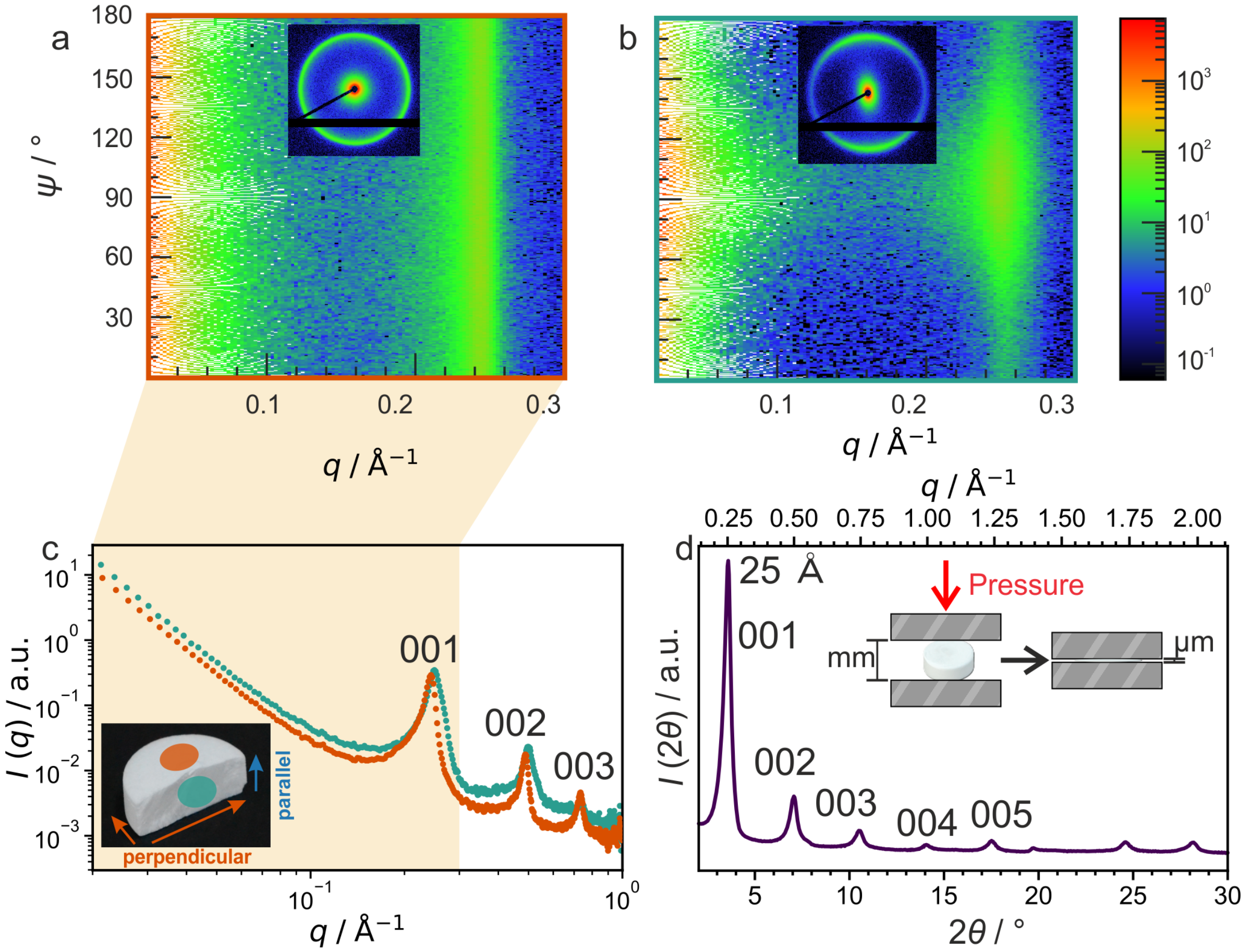

**Figure 3.** a, b) Polar representations of the 2D SAXS intensity (scattering vector $q$ vs. azimuthal angle $\psi$) measured with incident beam parallel (a) and perpendicular (b) to freezing direction, respectively, for Hec-PVP-60-40 aerogel (2.5 wt%). The insets show the corresponding original 2D SAXS detector patterns (intensity $I(q)$ vs. $q$). Due to the centrosymmetric nature of the scattering pattern, the azimuthal range from 180° to 360° is equivalent to that from 0° to 180°. c) Scattering intensity profile, $I(q)$ highlighting interlayer spacings of the hectorite-polymer assemblies. The inset illustrates the scattering geometries used for SAXS measurements. Compared to the XRD data, the Bragg reflections exhibit significant geometric peak broadening related to the large sample thickness. d) XRD pattern of the corresponding mechanically compressed aerogel with a series of basal *(00l)* reflections, confirming preservation of the hybrid Bragg stack structure. The inset illustrates the preparation and dimensions of the compressed specimens used for XRD analysis.

To complement the structural characterization, SAXS measurements were performed on aerogels, since they provide the possibility to determine whether the preferential pore alignment is coupled to the pore-wall Bragg-stack structure. This correlated analysis is possible because the forward scattering at low scattering vectors ($q < 0.15$ Å$^{-1}$) is dominated by the network architecture, whereas the scattering at higher $q$ values ($q > 0.15$ Å$^{-1}$) contains information on the orientation and periodic organization of the restacked hectorite-polymer assemblies, including their characteristic basal reflections. Figure 3 displays the conventional 2D SAXS patterns (inset) alongside the corresponding polar representations ($\Psi$ vs. $q$) acquired with the incident beam oriented parallel and perpendicular to the freezing direction. When the incident beam was aligned parallel to the freezing direction, the resulting 2D SAXS forward scattering of the aerogels ranged from isotropic (Hec-1PEG) to slightly rectangular with four-fold symmetry (Hec-PVP-50/50) (Figure S8). The nearly isotropic scattering pattern indicates that, on a macroscopic scale, the pore walls are statistically distributed over all azimuthal directions within the cross-sectional plane, confirming the SEM and CT analyses. Additionally, the faceted four-fold symmetric scattering pattern in the case of Hec-PVP-50/50 indicates that macroscopic isotropy does not necessarily imply circular pore cross-sections. Instead, the pore walls can exhibit a preferred local orthogonal arrangement, consistent with rectangular or bridged lamellar pore walls arranged concentrically along the freezing direction.

A markedly different behavior is observed when the samples are analyzed perpendicular to the freezing direction, probing a plane containing both the parallel and perpendicular structural axes, where the 2D SAXS patterns become strongly anisotropic and elongated (dumbbell-shaped) (Figure 3b). This scattering signature is consistent with the high aspect ratio of the pore walls and their preferential alignment along the freezing direction. The directional dependence becomes even more apparent in the polar representations of the 2D scattering patterns (Figures S8 and S9) and is present for all aerogel compositions. Moreover, these patterns reveal that the spatial orientation of the hectorite nanosheets follows that of the surrounding pore walls; thus, the hectorite nanosheets are co-oriented without phase segregation and strongly uniaxially aligned parallel to the growth direction of the ice crystals, with polymer chains intercalated between the silicate layers (cf. the azimuthal 1D profiles extracted from the polar representations in Figure S10). Specifically, the 1D azimuthal intensity profiles confirm a pronounced concentration of scattering intensity around a preferred orientation, corroborating the structural alignment already observed in the SEM micrographs (Figure S11).

Furthermore, to examine the crystalline interlayer structure in greater detail without the geometric smearing inherent to thick aerogel monoliths, the aerogels were compressed into plastically deformed thin films and analyzed via XRD (Figure 3d and S12).[37] Confirming the SAXS results, the 00l basal reflections of hectorite appear at almost identical d-spacings, demonstrating that the defined polymer intercalation within the Hec nanosheets remains unaffected by mechanical compaction. The d-spacing obtained from the $q$-positions of the SAXS Bragg reflections (26 Å for Hec-PVP-60/40) agrees closely with the value determined by XRD (25 Å for the same aerogel). Other than the narrowing of the Bragg reflection peaks in the case of XRD, no significant differences were observed between the d-spacing values determined by SAXS and XRD (Table S5). The measured d-spacing of 25 Å is slightly larger than the 23 Å reported for corresponding spray-dried films of Hec-PVP-60/40, which is probably inherent to the different fabrication process.[25] In addition, although Hec, PVP, and PEG are intrinsically hygroscopic materials, previous studies have shown that polymer intercalation within the hectorite galleries strongly suppresses moisture-induced swelling through polymer-cation complexation and nanoscale confinement. The occasionally larger $d$-spacing observed in the present aerogels therefore suggests that a limited degree of additional moisture uptake remains possible, despite the confined hybrid assemblies. Compared with dense spray-dried films, the highly porous aerogel architecture provides a substantially larger accessible surface area, which may facilitate equilibration with ambient humidity. To minimize such effects, all aerogels were stored under inert atmosphere and exposure to ambient conditions was kept to a minimum prior to characterization.

XRD measurements of the aerogels reveal that the hybrid Bragg stacks are preserved after ice templating and freeze-drying, and the polymer composition determines the regularity of the stacking. In Hec-2PEG and Hec-PVP-60/40, we observed the presence of up to five higher-order basal *(00l)* reflections, indicating a well-defined periodic interlayer organization in these compositions. It is remarkable that the freeze-casting process results in a comparable nanoscopic ordering that has previously only been achieved *via* spray-coating. The emergence of such highly ordered Bragg stacks has been known to critically depend on the ratio between Hec and polymer.[25] However, we also expected such well-ordered Bragg stacks for the Hec-1PEG and Hec-PVP-50/50 compositions. Higher-order reflections are weak or absent beyond the third order in these two cases, which indicates a reduced long-range interlayer ordering in these two systems. Whereas the reason for this difference in interlayer ordering within the pore wall architecture is unclear at this stage, it offers a useful basis for assessing the influence of the hierarchical anisotropic structure on macroscopic thermal transport through such aerogels.

Summarizing the sample fabrication and structural analysis, we conclude that the freeze-casting of nematic Hec-polymer dispersions results in hierarchical, anisotropic structures on various length scales. Depending on the exact Hec-polymer composition, the pore walls exhibit long-range 1D Bragg stack ordering with nanometer-scale periodicity. The pore walls themselves are anisotropically oriented based on the freeze-casting process and constitute an open-porous structure. The pores are a few to tens of µm in diameter, whereas the pore walls are only 15 nm to 20 nm thick. The coexistence of anisotropic pore architecture and ordered hectorite-polymer assemblies is expected to influence thermal transport properties in a direction-dependent manner. Therefore, the thermal conductivity of the aerogels was investigated parallel and perpendicular to the freezing direction.

## Thermal properties of hectorite-polymer aerogels

Thermal conductivity measurements parallel to the freezing direction ($k_{\parallel}$) were determined using MTPS (Figure 4a). The results indicate that the overall heat transport is largely influenced by the solid content rather than by the specific hectorite-polymer composition (Figure 4b). For all investigated systems, $k_{\parallel}$ increased systematically with increasing solid content, consistent with increasing the aerogel density and decreasing its porosity. In contrast, only comparatively small differences were observed among the individual PVP- or PEG- containing systems at a given solid content. Owing to the high porosity ranging from 97.8 % to 99.3 %, at 1.5 wt% solid content, a thermal conductivity as low as $20 \pm 1$ mW $m^{-1}$ $K^{-1}$ was achieved for Hec-1PEG, whereas the conductivity values increased to $31 \pm 1$ mW $m^{-1}$ $K^{-1}$ for Hec-PVP-50/50 at the highest prepared solid content of 3.5 wt%. As a reference, the pure hectorite aerogel without any intercalated polymer in the pore walls exhibited a thermal conductivity of $33 \pm 1$ mW $m^{-1}$ $K^{-1}$ under identical processing conditions. In addition, the MTPS measurements were also found to depend on the applied contact force. Increasing the contact force from 1 to 2 N resulted in a slight increase in the measured thermal conductivity across all aerogel samples (Figure S13). This increase is attributed primarily to improved thermal contact between the sample and the sensor and may also be associated with a slight compression of the aerogel structure, leading to an increase in its local density.

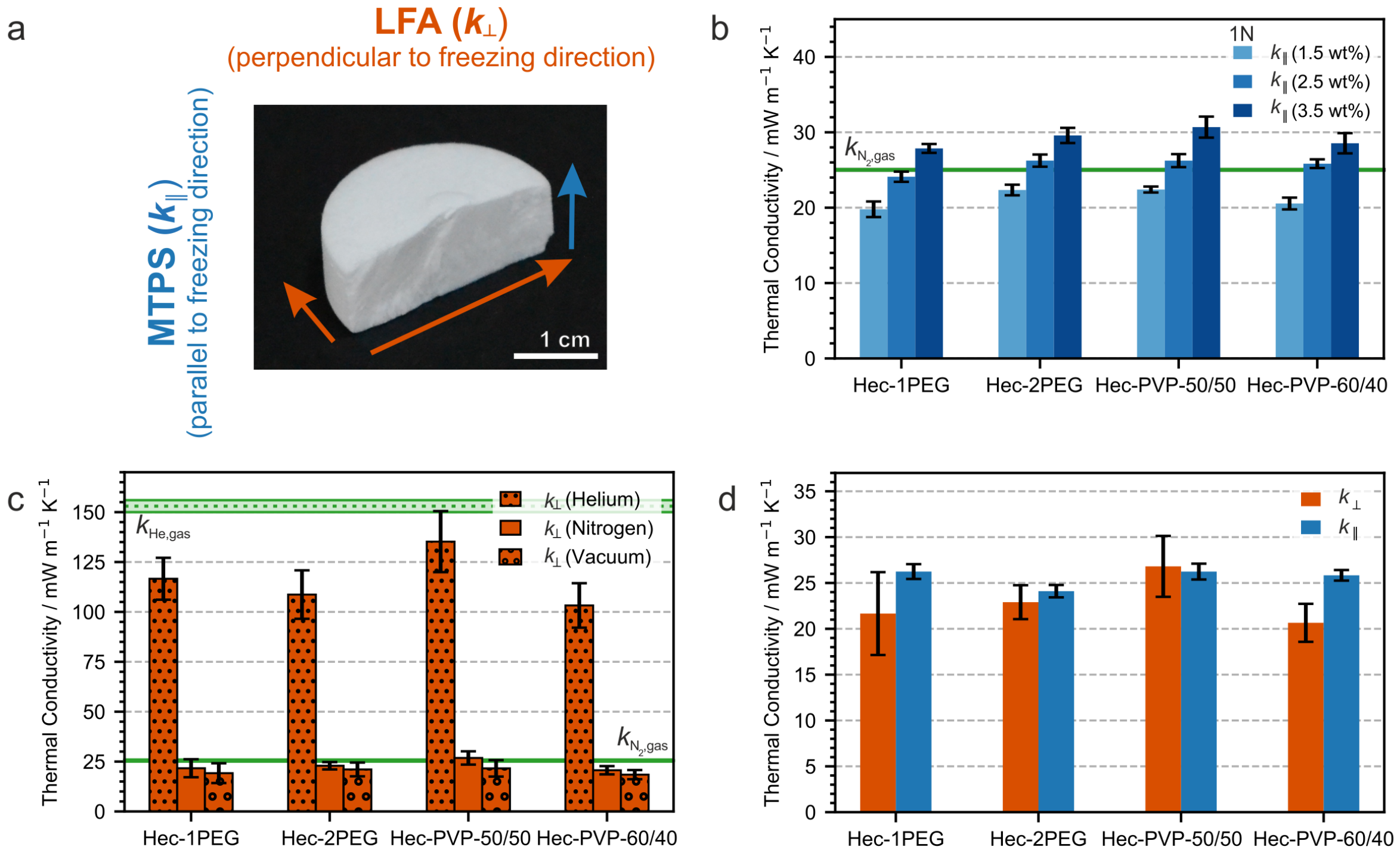

**Figure 4.** a) Illustration of the MTPS and LFA configurations used to measure thermal transport parallel and perpendicular to the freezing direction, respectively. b) Thermal conductivity measured parallel to the freezing direction for aerogels with varying solid contents using MTPS applying a contact force of 1 N between the sensor and the aerogel surface. c) Thermal conductivity measured perpendicular to the freezing direction under nitrogen, helium, and vacuum environments. The dashed and solid horizontal shaded bands indicate thermal conductivity of helium[38] and nitrogen[39] gas under ambient conditions, respectively. d) Comparison of thermal conductivity measured parallel and perpendicular to the freezing direction for aerogels at 2.5 wt% solid content. Error bars represent the standard deviation obtained from multiple measurements on two distinct samples.

Thermal conductivity values perpendicular to the freezing direction ($k_\perp$) were determined from thermal diffusivity measurements obtained by light flash analysis (LFA) in combination with the aerogel density and the specific heat capacity of the pore wall (Table S2). They also did not show a systematic dependence on the Hec-polymer composition (Figure 4c). Measured in a nitrogen atmosphere, Hec-PVP-60/40 exhibited the lowest $k_\perp$ ($21 \pm 2$ mW m$^{-1}$ K$^{-1}$), whereas Hec-PVP-50/50 showed the highest value ($27 \pm 3$ mW m$^{-1}$ K$^{-1}$) at a solid content of 2.5 wt%. Compared to the $k_\parallel$ measurements, the thermal conductivity was slightly lower for most material systems, which was expected since the pore walls are oriented perpendicular to heat transport. Nevertheless, the structural anisotropy did not translate into an equally significant thermal transport anisotropy. The highest thermal anisotropy among the investigated aerogels was obtained for Hec-PVP-60/40 with an anisotropy ratio of about 1.25 (Figure 4d).

Owing to the extremely low solid content, the pore-filling medium is expected to dominate the effective thermal conductivity of the aerogel. To investigate this contribution, LFA measurements of $k_\perp$ were also performed in an environment of helium. To assess the contribution of heat conduction through the solid framework, additional measurements were conducted under vacuum ($<10^{-3}$ mbar). Under vacuum, effective thermal conductivities ($k_\perp$) ranging from $18 \pm 2$ to $22 \pm 4$ mW m$^{-1}$ K$^{-1}$ were obtained (Figure 4c). These values are only slightly lower than those measured under nitrogen, highlighting the exceptional thermal insulation performance of the aerogel pore walls. No composition dependence was observed, as in the measurements in $N_2$. In contrast, measurements performed under a helium atmosphere yielded substantially higher thermal conductivities, reaching up to 135 mW $m^{-1}$ $K^{-1}$, which can be clearly attributed to the high thermal conductivity of helium gas ($k_{He,gas} \approx 150$ mW $m^{-1}$ $K^{-1}$) inside the pores. We find a similar increase in the thermal conductivity for all Hec-polymer compositions when exposed to He. However, considering the overwhelming contribution of the gas phase, the measured thermal conductivity in this direction is also lower than expected based on the surrounding gas atmosphere. Given that the pore dimensions in our systems are several orders of magnitude larger than the mean free path of the gas molecules, the gas-phase conduction is unlikely to be affected by Knudsen confinement and should remain similar to its bulk value ($k_{air,gas} \approx 26$ mW $m^{-1}$ $K^{-1}$, $k_{He,gas} \approx 150$ mW $m^{-1}$ $K^{-1}$). This suggests that heat transport through the gaseous phase is hindered by the interconnected lamellar pore architecture generated by directional freeze-casting. Heat transfer across the pore walls, therefore, should be understood as an interfacial resistance. Consequently, we interpret the thermal transport perpendicular to the freeze-casting direction to be dominated by the bulk gas thermal conductivity and the thermal interface resistances between the pore and pore wall.

These combined contributions are, however, not sufficient to clarify the low $k_{\parallel}$. Compared to other systems reported in the literature,[8, 10, 22, 40-42] our systems stand out due to their ultralow thermal conductivity along the freezing direction. Especially for the high-porosity samples (1.5 wt% and 2.5 wt%), the measured results are comparable to or even lower than those for air. This is even more surprising as the thermal transport along the pure pore wall material has been reported to range from ~2000 mW $m^{-1}$ $K^{-1}$ to 4000 mW $m^{-1}$ $K^{-1}$.[26] Even the transport perpendicular to the Bragg stack nanostructure within the pore wall ranges from 80 mW $m^{-1}$ $K^{-1}$ to 150 mW $m^{-1}$ $K^{-1}$ and therefore exceeds the theoretically possible thermal insulation. Consequently, thermal interface resistances between the gas phase and the pore wall similar to $k_{\perp}$ as well as a substantially reduced thermal conductivity of the pore wall itself need to be considered to explain our measurement. The confinement of the pore wall materials to < 20 nm can be a potential reason for a marked reduction of their thermal transport properties. The reported thermal conductivities of the Hec-polymer systems have been determined on substrate-supported few µm-thick samples for $k_{\perp}$, and free-standing ~ 50 µm-thick samples for $k_{\parallel}$ both being at least two orders of magnitude thicker compared to the < 20 nm pore walls in the aerogels under consideration here. Thus, the reported $k_{\perp}$ and $k_{\parallel}$ can be regarded as bulk values despite their inherent nanoscale Bragg stack structure. A correlation between the thin film thickness and a reduction of the in-plane thermal conductivity has been shown for a few, related material classes such as $Al_2O_3$ layers,[43] silicon membranes,[44] and exfoliated and restacked hBN films.[45] These studies addressed a similar range of layer thicknesses from a few µm to a few nanometers. Consequently, the confinement imposed on the hybrid materials investigated here represents a plausible explanation for their apparently reduced in-plane thermal conductivity. Additionally, while the pore walls are anisotropically ordered on a macroscopic scale, the heat transport along them does not proceed along uninterrupted pathways but instead traverses numerous interfaces between adjacent layered assemblies as well as bridges connecting the lamellar pore walls. As a result, the combination of this tortuous pathway, the interfacial thermal resistances between adjacent pore walls and the confinement-induced reduction of the inherent pore wall conductivity results in the very low contribution of the solid framework to the overall thermal conductivity.

# CONCLUSION

Hybrid clay-polymer aerogels were successfully prepared by directional freeze-casting of nematic dispersions comprising synthetic hectorite nanosheets and intercalated PEG or PVP polymers. SEM, micro-/nano-CT, SAXS, and XRD analyses demonstrated that freeze-casting produced anisotropic lamellar pore architectures while largely preserving the layered nanoscale hectorite-polymer assemblies within the pore walls. The structural anisotropy introduced by freeze-casting extends across multiple length scales, with coupled hierarchical alignment from the microscale porous network to the nanoscale organization of the hybrid layered assemblies.

The significant structural anisotropy resulted in only a moderate thermal anisotropy. More striking, however, is the ultralow thermal conductivity observed for all Hec-polymer compositions, which is, for samples with a porosity > 98%, even lower than that of the surrounding atmosphere. We attribute these results to the unique properties of the liquid nematic clay-polymer dispersion. Upon freeze-casting, exceptionally thin pore walls form with mostly < 20 nm thickness. Concomitantly, the pore size also ranges from a few µm to a few tens of µm, in the smaller range of what is typically achieved via freeze-casting. As a result, the Hec-polymer dispersions are transferred into finely structured porous networks, where the interplay of three contributions results in the strong thermal insulation of the solid framework: i) tortuous pathways (depending on the transport direction), ii) interfacial thermal resistance between adjacent pore walls and iii) confinement-induced reduction of the pore wall thermal conductivity. The hybrid pore walls exhibit, furthermore, an interfacial thermal resistance to their surrounding atmosphere that additionally attenuates the thermal conduction across the gas phase.

Our results demonstrate that anisotropic nanoscale building materials and anisotropic lamellar pore walls do not necessarily translate into strongly anisotropic macroscopic thermal transport when incorporated into a highly porous aerogel architecture. Furthermore, despite the comparatively high thermal conductivity of the constituent materials, the processing-induced confinement causes a substantial attenuation of the heat transport along the solid framework. Consequently, macroporous aerogels with effective thermal conductivities as low as $18 \pm 2$ mW $m^{-1}$ $K^{-1}$ were obtained.

## ACKNOWLEDGEMENT

The authors gratefully acknowledge Lena Heßdörfer for her contribution in sample preparation and measurements, Leonie Volkmann and Martina Heider for SEM imaging, Jianqi Zhang for Au thermal evaporation, Stefan Rettinger for the preparation of the Blender renderings, Viktoria Veitengruber for 3D printing moulds, and Maximillian Theis for assistance with photographing the samples. We gratefully acknowledge financial support by the German Research Foundation (DFG) within the frameworks of the Collaborative Research Centre 1585 “MultiTrans” (project number 492723217), 1411 “Design of Particulate Products” (Project-ID 416229255) and Research Training Group GRK 3103 “Correlative Materials Microscopy: From nanostructured functional films to hierarchical functional materials (CorMic)” (Project-ID 537140136). GS and SC acknowledge financial support from the German Federal Ministry of Education and Research (BMBF; now Federal Ministry of Research, Technology and Space, BMFTR) within the project NaNi-Batt (grant no. 03XP0520A), and from the German Federal Ministry for Economic Affairs and Climate Action (BMWK; now Federal Ministry for Economic Affairs and Energy, BMWE) within the projects 3DPrintBatt (grant no. 16BZF351D) and CoCoBatt (grant no. 01IF23676N). They further acknowledge funding by the Deutsche Forschungsgemeinschaft (DFG, German Research Foundation) within the Reinhart Koselleck project MC-Multi (project no. 560044314) and by the Federal Ministry of Research, Technology and Space (BMFTR) within the Eurostars 3 project CORRELYZE (grant no. 01QE2624D).

## Data availability statement

Data will be provided by the authors upon reasonable request.

# Supporting Information

## Thermally Insulating Clay-Polymer Hybrid Aerogel with Hierarchical Structural Anisotropy

*Sudeshna Sahoo[1], Ingmar Pietsch[1], Johannes Reinisch[2,3], Veronika Schon[2], Alexander Kichigin[2], Rajkumar Kolan[3], Daniel Augsburger[3], George Sarau[3], Silke Christiansen[3,4], Erdmann Spiecker[2], Benjamin Apeleo Zubiri[2], Ulrich Mansfeld,[1,5,6] Qimeng Song[1], Sabine Rosenfeldt[1,5], Josef Breu[1,5,7], and Markus Retsch[1,5,6,7,8]**

E-mail: retsch@uni-bayreuth.de

# Supporting Text 1

## X-ray micro- and nano-computed tomography (μCT and nano-CT)

### *Sample preparation*

Both measurements were performed on a Hec-PVP-60/40 aerogel with a solid content of 2.5 wt% (bulk density 25.2 mg $cm^{-3}$, porosity 98.6 %, see Table S2), synthesized as described in the Experimental Section of the main text. The cylindrical monolith (diameter 2.1 cm, height 0.7 cm) was stored under argon until preparation and first cut into two halves parallel to the freezing direction with an ultrasonic cutter. For μCT, a small piece was then taken from the region of interest close to the centre of the cut face. Because the field of view of the 40× objective is less than 300 μm and the reconstruction works best when the specimen lies completely within it, the piece had to be shaped as a thin, tapered tip, which cannot be obtained reliably by breaking.[1] To reduce deformation of the fragile network, the piece was therefore cooled in liquid nitrogen for 5 min, as for the SEM samples (Experimental Section of the main text), and cut with a razor blade against the freezing direction. Nevertheless, the applied force locally compacted the material at the cut surface (**Figure 2a, YZ slice**). The prepared piece was glued onto the flat-cut tip of a wooden toothpick, which was fixed on the sample holder for the measurement.

For nano-CT, a fragment of the same specimen was prepared in the same way (cooled in liquid nitrogen and cut with a razor blade) and glued onto a tomography tip with conductive silver adhesive (Acheson Silver DAG 1415).

### *Data acquisition*

The three-dimensional pore structure was imaged with a laboratory μCT (ZEISS Xradia Versa 620) at Fraunhofer IKTS in Forchheim, Germany. The tomogram was acquired with the 40× objective and without binning at a tube voltage of 40 kV and a power of 3 W, without source filter. The source–sample and sample–detector distances were 10.87 mm and 10.18 mm, respectively. A total of 1201 projections were recorded over 360°, each averaged from ten frames with an exposure time of 4 s, resulting in an acquisition time of about 13.3 h. Earlier test scans with larger source and detector distances were affected by sample drift and streak artefacts.

Nano-CT was performed with a ZEISS Xradia 810 Ultra X-ray microscope equipped with a rotating chromium anode, which provides quasi-monochromatic radiation of 5.4 keV. Zernike phase contrast was used to enhance the visibility of the low-density material. The data were acquired in the large-field-of-view mode (nominal spatial resolution 150 nm): 901 projections over 180°, one frame of 65 s each, on a 1024 × 1024 detector with a pixel size of 63.7 nm, i.e. a field of view of 65 × 65 $μm^2$. Table S3 summarises the acquisition, reconstruction and analysis parameters of both measurements.

### *Reconstruction*

The μCT tomogram was reconstructed with the ZEISS Scout-and-Scan Reconstructor using the Feldkamp–Davis–Kress (FDK) filtered back-projection algorithm for cone-beam geometry.[2] The reconstructed volume comprises 1742 × 2020 × 1956 voxels with an isotropic voxel size of 0.142 μm, corresponding to a field of view of about 247 × 287 × 278 $μm^3$.

The nano-CT projections were aligned and reconstructed with in-house Python scripts based on NumPy,[3] SciPy,[4] scikit-image,[5] PyTorch[6] and the ASTRA Toolbox[7]. The lateral shifts were obtained from cross-correlation of neighbouring projections and the vertical shifts from the row sums of the projections; a remaining slow lateral drift was corrected by passive auto-focus,[8] i.e. by making trial reconstructions as sharp as possible. The aligned tilt series was reconstructed at full resolution with SIRT[9] (ASTRA Toolbox, GPU, 100 iterations, no non-negativity constraint), giving 988 × 968 × 968 voxels of 63.7 nm.

### *Segmentation*

The µCT data were analysed with a dedicated workflow in XamFlow (Lucid Concepts AG), based on the procedure established in an earlier µCT study.[10] After import of the volume, noise was reduced with a median filter. The pore walls were segmented by global thresholding (grey-value range 26 857 to 65 535 of the 16-bit data). The threshold was chosen interactively as the value at which the noise in the pore space was suppressed while the walls remained continuous. It lies at 24 % of the mean wall maximum above the pore grey level (determined from the wall profiles described below). A specimen envelope was built using a Local Augment (LA) step, so that the surrounding air was not counted as pore space.[11] LA is a geometry-based method for quantifying 3D microstructure in binary X-ray volumes: for each voxel, a distance transform is computed and rays are cast in many directions over the unit sphere (Fibonacci sampling, GPU-parallel ray marching); the forward and backward ray lengths assign each voxel a characteristic size and a directional extent. The solid and pore volumes were then measured inside the envelope.

The nano-CT reconstruction was segmented in the same way as the µCT data, with in-house Python scripts: after a 3 × 3 × 3 median filter, the pore walls were segmented with one global grey-value threshold, and isolated clusters smaller than 0.05 $µm^3$ (200 voxels) were removed. The threshold was set to 25 % of the typical wall maximum above the air grey level, the lowest value at which practically no noise is segmented. The segmentation follows the walls, including faint ones (**Figure S6a**); the segmented walls are 0.37 µm wide (median along the wall normal; FWHM of the wall profile 274 nm). A specimen envelope (segmented walls closed with a 4.1 µm sphere, holes filled, 38 370 $µm^3$) was used so that neither the air around the fragment nor the ring artefact at the edge of the reconstructed field was counted as pore or wall.

### *Pore size and spatial resolution*

For µCT, the open pore size was determined with the LAd module of XamFlow (measure: diameter), applied to the pore phase. The diameter measure, LAd, is the mean straight-line distance that can be traversed from a voxel inside the respective phase, averaged over all ray directions. For each diameter value, the number of voxels was related to the total number of voxels of the pore phase, giving volume-weighted distributions. The analysis was carried out for the full volume and for a volume of interest (VOI) of 404 × 470 × 679 voxels (57 × 67 × 96 $µm^3$), which was cropped from the interior of the specimen, away from the compacted cut surface and the specimen boundary. Because the VOI lies entirely within the material, no envelope was required there.

For nano-CT, the same measure was computed with in-house Python scripts (64 ray directions, $2 × 10^5$ random pore voxels, volume-weighted) for the whole fragment inside the envelope and for its interior. Because the fragment, a few tens of micrometres across, is too small for a box-shaped VOI that keeps a distance from all its surfaces, the interior was defined by depth: only pore voxels at least 6 µm below the fragment surface were used as starting points. Like the µCT VOI, this excludes the region near the surface. The depth of 6 µm was chosen from the apparent porosity as a function of depth below the surface, which is reduced in a layer compacted during preparation and constant from about 6 µm on (**Figure S6c**); the apparent porosity of the interior refers to the same region.

The spatial resolution of the µCT data was determined independently of the segmentation. It was derived from the mean grey-value profile across the walls, which was obtained from 55 isolated, straight wall segments in 12 reconstructed slices perpendicular to the rotation axis. For each wall, a profile of ± 3.5 µm was sampled perpendicular to the wall (step 0.142 µm, averaged over three parallel lines), aligned at the wall centre and normalised to the pore grey level (most frequent grey value of the slice, as for nano-CT) and the wall maximum. The full width at half maximum (FWHM) of the mean profile gives the apparent width of the walls in the reconstruction. As in Götz et al., who used the same instrument and objective, the FWHM serves as a measure of the spatial resolution.[12]

For nano-CT, the mean grey-value profile across the walls was determined in the same way, but in 3D: 4000 sheet-like wall points were detected automatically (Hessian analysis) in a central 16 µm cube, and profiles of ± 0.64 µm (step 16 nm) were sampled along the local wall normal, aligned at the wall centre and normalised to the grey level of the air (the most frequent grey value of the reconstruction; 0) and the wall maximum (1). A 2D evaluation in reconstructed slices, restricted as for µCT to walls cut approximately perpendicularly, gives the same FWHM within 2 % (280 nm in 2D instead of 274 nm in 3D).

# Supporting Text 2

## Results of the µCT and nano-CT evaluation

### *Three-dimensional pore architecture*

To complement the two-dimensional SEM cross-sections, the pore architecture of the 2.5 wt% aerogel was imaged in three dimensions by laboratory µCT (Figure 2) and laboratory nano-CT (Figure S4). Although the pore walls are only 6–24 nm thick (Fig. S2), they are clearly visible in the µCT reconstruction as bright, sheet-like features (Figure 2a). Since the walls occupy just a small fraction of a voxel, they are imaged through partial volume effects, most likely enhanced by propagation-based phase contrast at the wall edges.[13] µCT therefore captures the arrangement and approximate spacing of the walls, but not their true thickness. In the slices parallel to the freezing direction (XZ, YZ), the walls form elongated lamellae connected by numerous bridges. In the XZ slice, they run approximately along the freezing direction, whereas in the YZ slice they appear inclined, probably due to a slight tilt of the small, hand-cut specimen around the X axis. Because the walls are below the resolution limit, they appear as fragments rather than continuous lamellae in a single slice. In contrast, the XY slice perpendicular to the freezing direction shows a cellular network without a preferred in-plane direction. This is consistent with the SEM orientation analysis (Figure 1e, f) and with the rotational symmetry about the freezing axis observed by SAXS (Figure 3a), and it visualises the interconnected pore architecture of the aerogel in 3D.

The observations from µCT are in line with nano-CT of a fragment of the same specimen (Figure S4), recorded at a 2.2-fold smaller voxel size. The pore walls are thin, wrinkled sheets (Figure S4a) that form a cellular network of polygonal cells a few micrometres across (Figure S4b). In contrast to µCT, the walls appear in the slices as continuous lines rather than as fragments. Near the fragment surface (upper part of the XZ and YZ slices), the walls are denser, probably compacted by the razor-blade cut as observed for the µCT specimen; the apparent porosity is reduced within about 6 µm of the surface (Figure S6c).

### *Spatial resolution*

According to SEM (Fig. S2), each pore wall is a sheet only 6–24 nm thick, far below the voxel size of both µCT and nano-CT measurements. In the reconstructions, the walls therefore appear with the width of the line-spread function of the respective measurement (Figures S5 and S6): the FWHM of the mean wall profile is 0.96 µm for µCT and 274 nm for nano-CT, i.e. nano-CT images the walls 3.5 times more sharply. Both profiles show negative side lobes caused by phase contrast. The nano-CT value corresponds to the approximate 3D resolution achieved on the specimen itself, including the voxel sampling, the alignment and the reconstruction; the nominal 150 nm of the large-field-of-view mode refers to 2D imaging of a test pattern. Whether a wall consists of one sheet or of several can be resolved only by techniques with higher resolving power than the wall thickness, such as scanning or transmission electron microscopy.

### ***Porosity and pore size***

Within the specimen envelope, the apparent porosity is 90.1 % for the µCT full volume, 90.6 % for the µCT VOI and 79.2 % for the whole nano-CT fragment and 85.8 % for its interior (Table S4). All values are clearly below the porosity of 98.6 % obtained from the bulk density (Table S1). This is expected, because the sub-resolution walls are broadened in the reconstruction. The apparent porosity therefore depends on the resolution and on where the segmentation places the wall boundaries, and it is not a material property. The apparent porosity of the nano-CT interior depends on the threshold (84–87 % for thresholds between 20 % and 30 % of the wall maximum). The remaining difference to µCT is consistent with the lower resolution of µCT, at which the walls are captured only partly, as fragments (see above), and with the about 90 times smaller volume of the nano-CT interior. Near the fragment surface, the apparent porosity is lower because the walls were compacted during preparation (Figure S6c).

In the µCT reconstruction, the open pore size differs clearly between the two selected volumes (Table S4). In the VOI, the pores have a mean size of 6.0 µm, with 80 % of the pore volume between 3.5 and 8.6 µm. In the full volume, the distribution is shifted to smaller sizes (mean 4.4 µm, 80 % between 1.9 and 6.8 µm). This shift results from the sample preparation: cutting with the razor blade compressed and deformed the network near the cut surface, so that the pores in this region were pushed together (Figure 2a, YZ slice). In addition, pores at the specimen boundary are truncated by the envelope. The VOI, which excludes both regions, therefore represents the undisturbed freeze-cast structure.

In correlation to µCT, nano-CT gives a mean pore size of 5.1 µm for the whole fragment (80 % of the pore volume between 1.8 and 8.9 µm) and of 6.3 µm for its interior (3.2–9.5 µm; Table S4). The interior value is close to the µCT VOI (6.0 µm; difference about 5 %), and the whole fragment shows the same shift to smaller sizes as the µCT full volume, because pores at its surface are truncated by the envelope and the walls near the surface are compacted (Figure S6c). The pore size distributions of the µCT VOI and of the nano-CT interior are shown in Figure 2 of the main text.

## Supporting Text 3

## Determination of aerogel porosity

The apparent density of the aerogels are detemined by geometric method, with measured volum and mass. The volume fractions of the solid content and the apparent porosities in the aerogel is then calcuaed with $V_{solid} = \frac{\rho_{aerogel}}{\rho_{thinfilm}}$, and $P_{app} = (1 - \rho_{aerogel}/\rho_{thinfilm}) \times 100\%$, respectively. The densities of the respective thin films $\rho_{thinfilm}$ are obtained from the literature.[14]

# Supplementary Figures

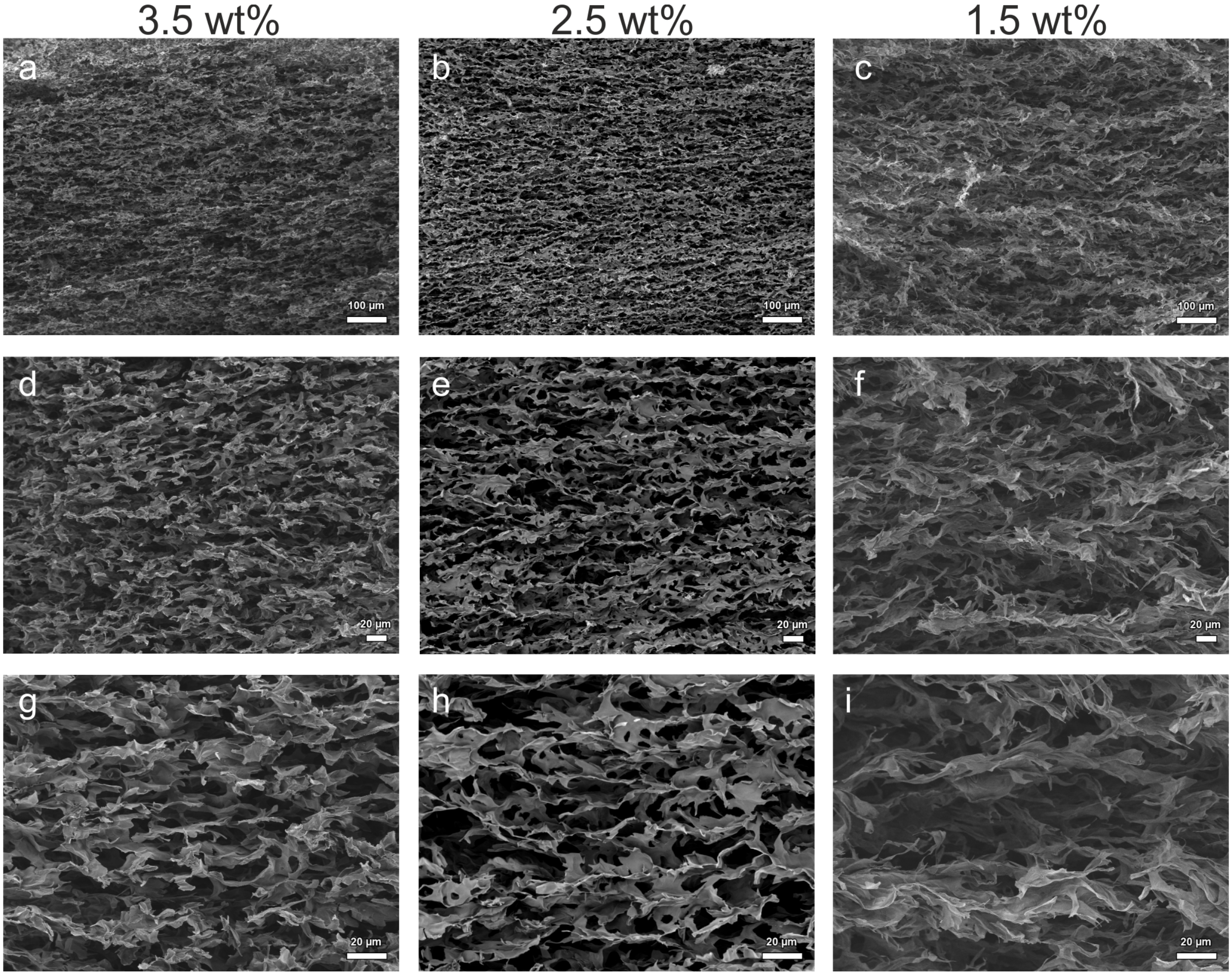

**Figure S1.** SEM micrographs of Hec-PVP-60/40 aerogels prepared at solid contents of 3.5, 2.5, and 1.5 wt%, acquired parallel to the freezing direction at different magnifications.

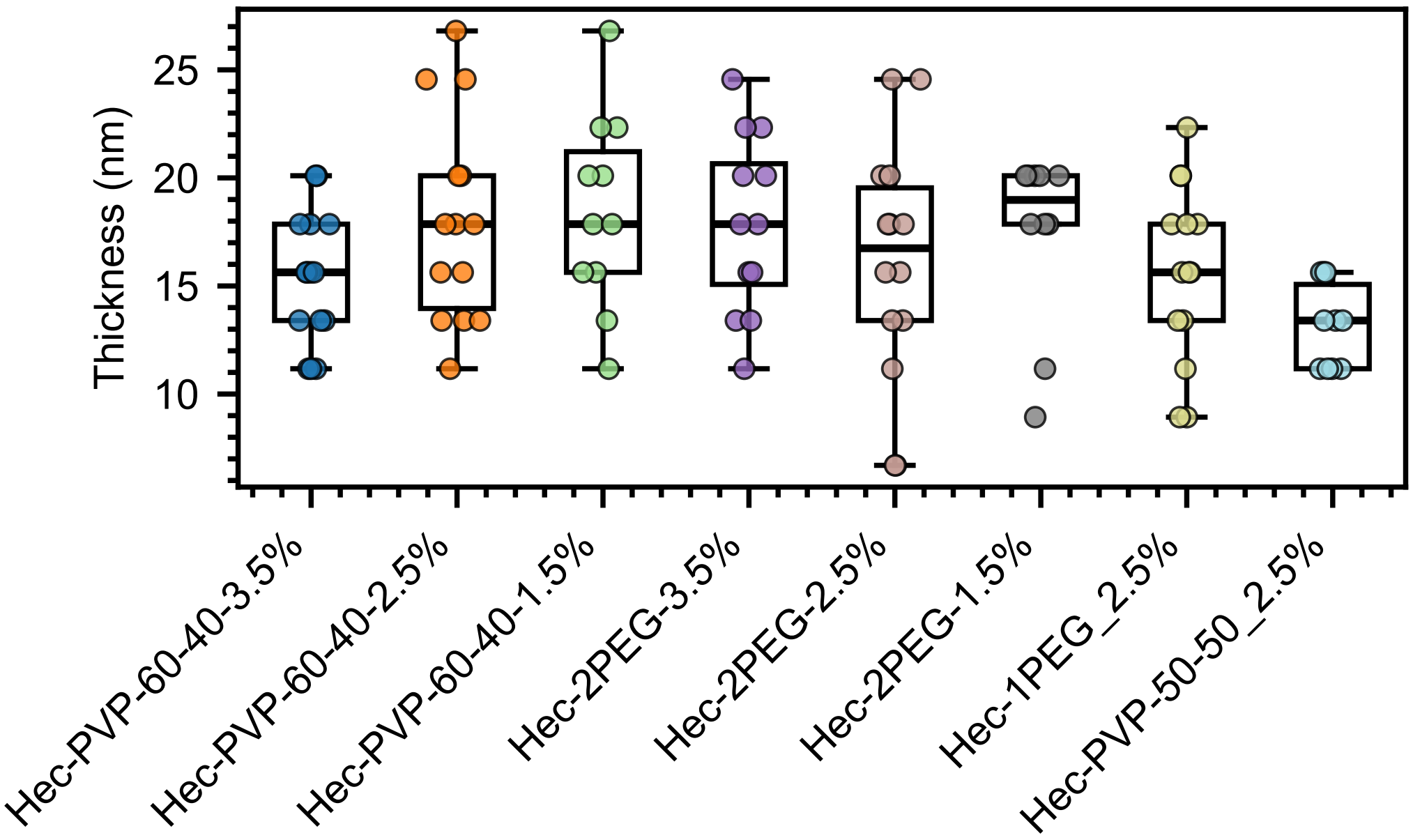

**Figure S2.** Pore-wall thicknesses determined from high-magnification SEM micrographs of the investigated aerogels. Across the different systems, the wall thickness is comparable and is averaged across all systems to 16.45 nm.

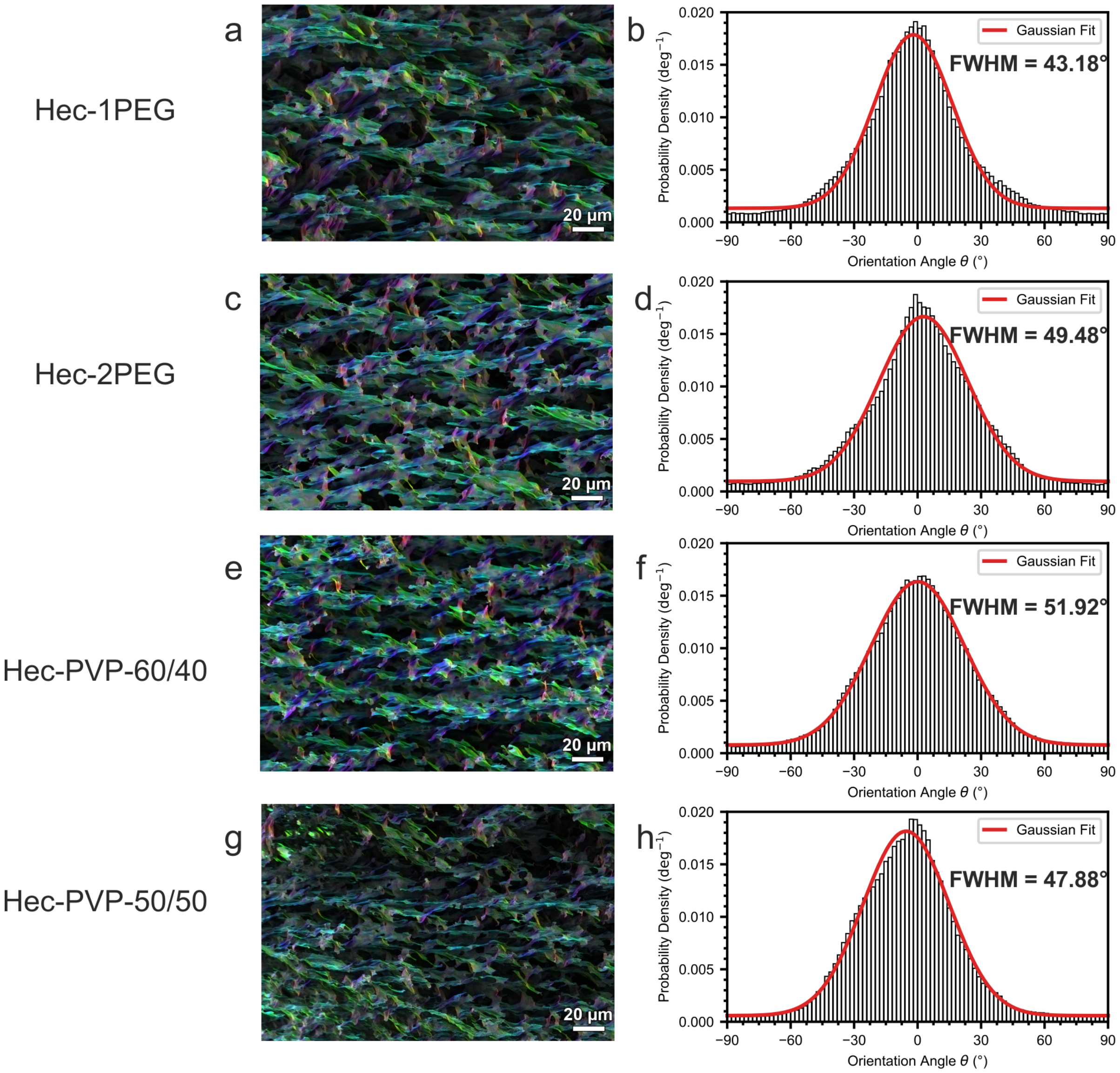

**Figure S3.** SEM micrographs colour-coded by local orientation using OrientationJ analysis for aerogels with a solid content of 2.5 wt%, together with the corresponding orientation distributions and Gaussian fits.

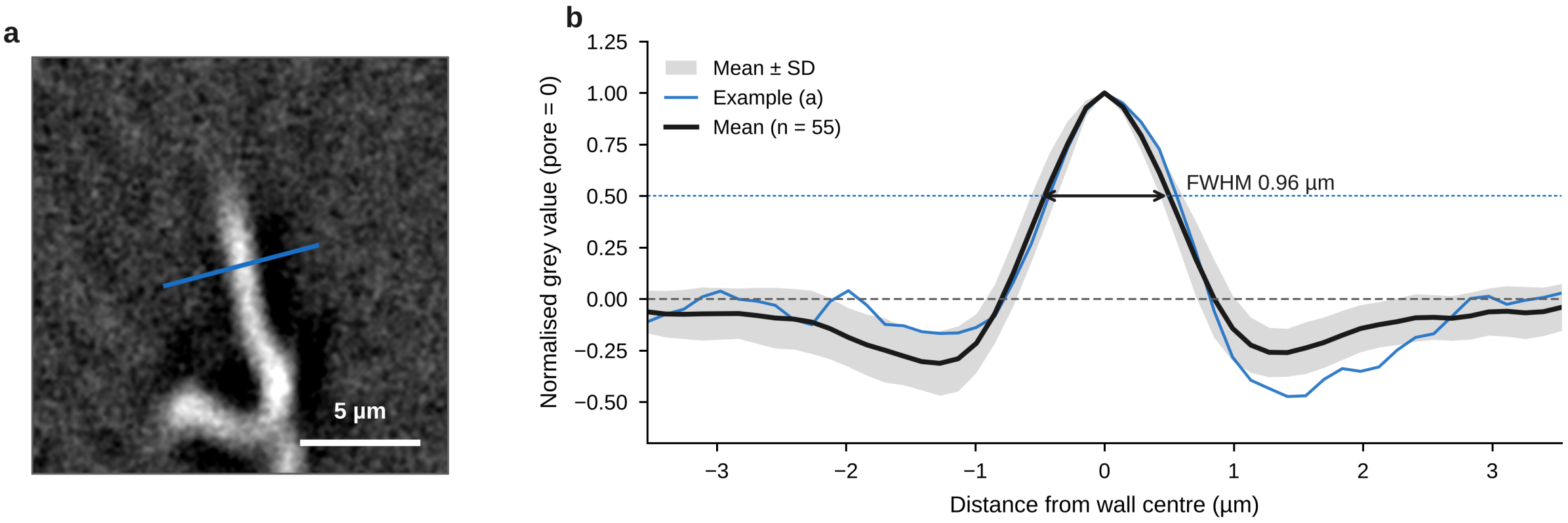

**Figure S4.** Mean grey-value profile across the pore walls in the µCT data, determined independently of the segmentation from 55 isolated wall segments in 12 reconstructed slices. (a) Example: section of a reconstructed slice with one of the line profiles (blue, ± 3.5 µm) drawn perpendicular to a pore wall. (b) Mean of the 55 profiles (black) ± standard deviation (SD) (grey) and the example from (a) (blue), aligned at the wall centre and normalised to the pore grey level (most frequent grey value of the slice, 0) and the wall maximum (1); the full width at half maximum (FWHM) of the mean profile is 0.96 µm. The pore walls (6–24 nm, Fig. S2) are much thinner than one voxel (0.142 µm), so the profile reflects the spatial resolution of the µCT measurement rather than the true wall thickness.

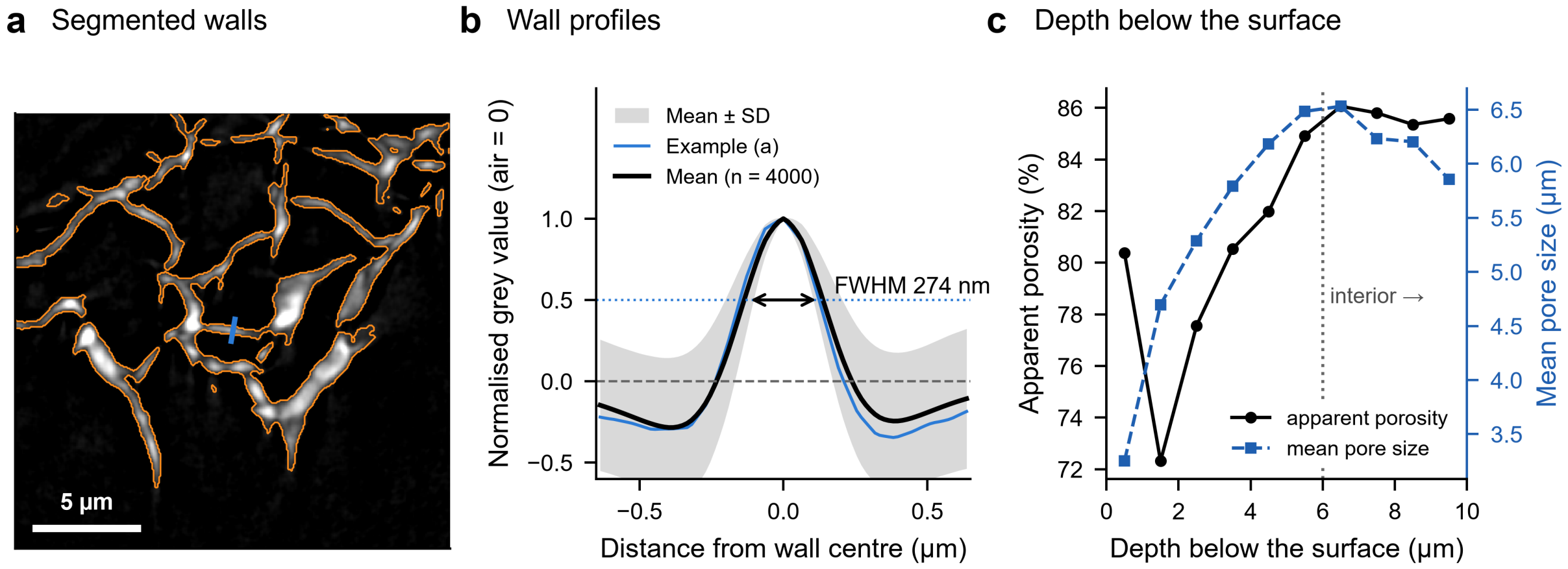

**Figure S5.** Segmentation, mean grey-value profile across the pore walls and depth dependence of porosity and pore size in the nano-CT data. (a) Segmented walls (orange outline) on a 20 µm detail of an XY slice with one of the wall profiles (blue); the segmentation (median filter and global threshold) follows the walls. (b) Mean of the 4000 profiles (black) ± SD (grey) and the example from (a) (blue), sampled in 3D along the wall normal, aligned at the wall centre and normalised to the air grey level (0) and the wall maximum (1); the FWHM of the mean profile is 274 nm. The pore walls (6–24 nm, Fig. S2) are much thinner than one voxel (63.7 nm), so the profile reflects the limited spatial resolution of the nano-CT measurement rather than the true wall thickness. (c) Apparent porosity (black) and mean pore size (blue) as a function of depth below the fragment surface (1 µm shells; pore size assigned to the depth of the start voxel); the interior evaluated in Table S4 begins at 6 µm (dotted line).

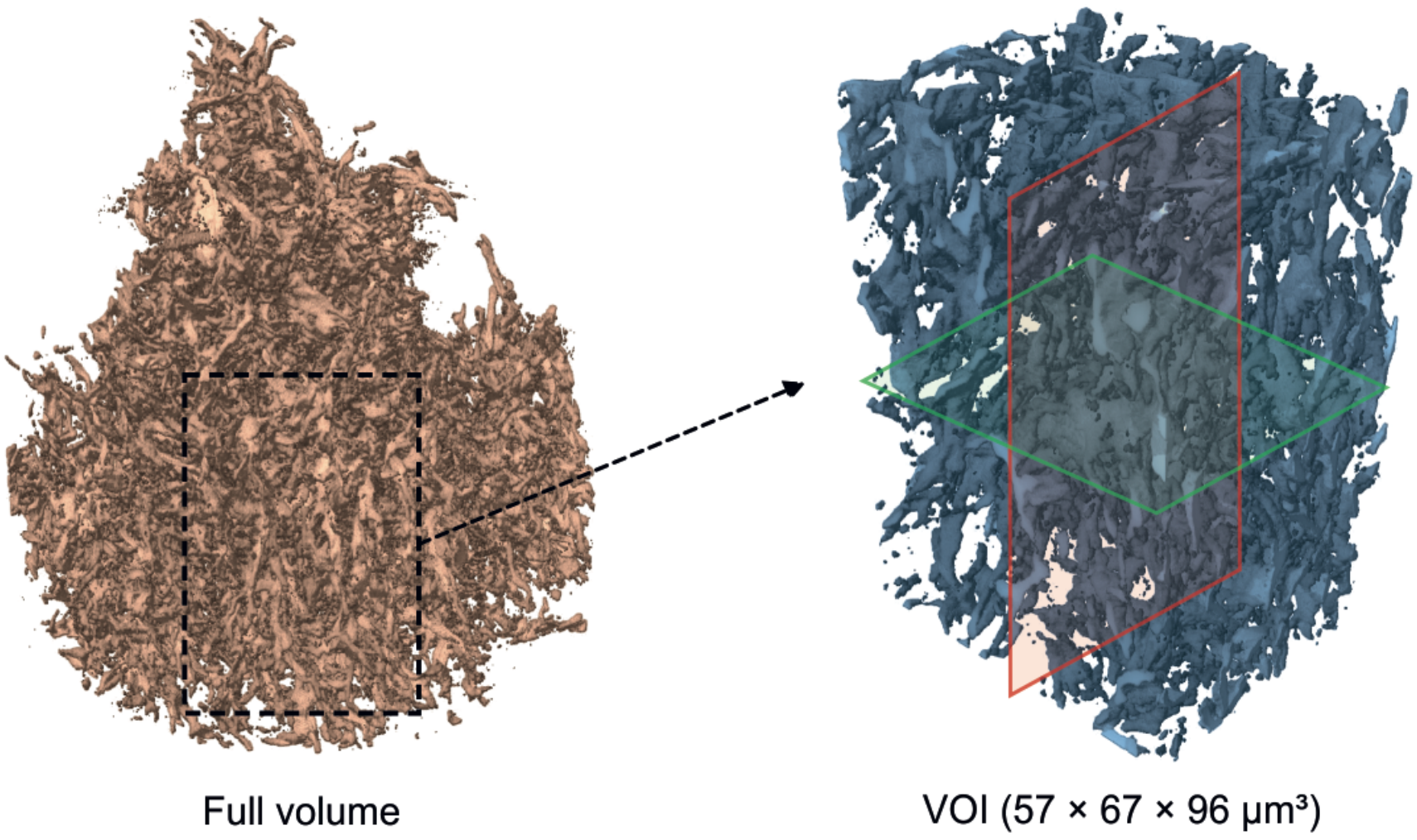

**Figure S6.** 3D renderings of the segmented pore walls of the full volume (dashed box: VOI) and of the volume of interest (VOI, 57 × 67 × 96 $\mu m^3$) used for the quantitative analysis

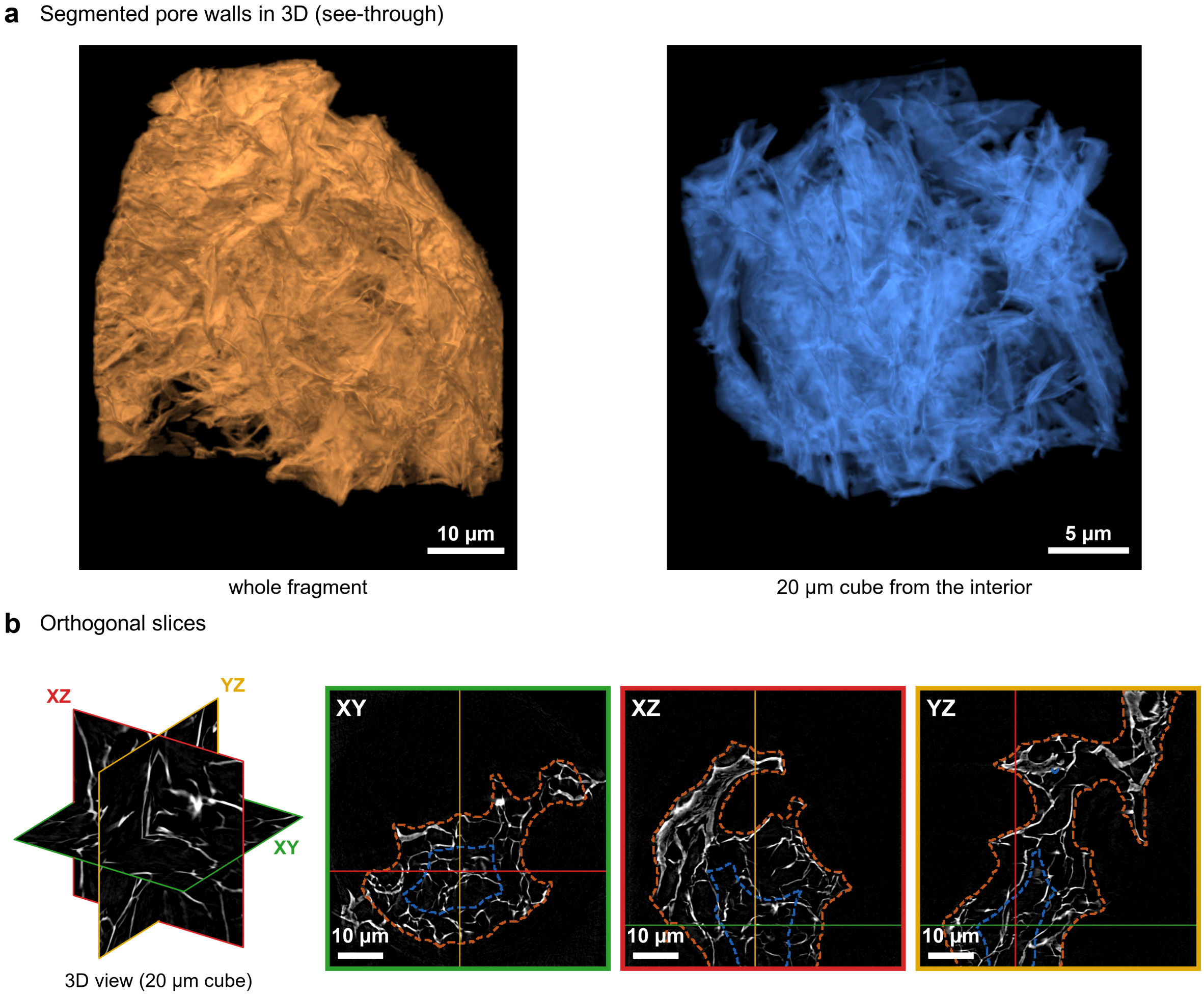

**Figure S7.** X-ray nano-tomography (nano-CT) of a fragment of the same specimen (ZEISS Xradia 810 Ultra, Zernike phase contrast, voxel size 63.7 nm). (a) 3D renderings of the segmented pore walls (semi-transparent) of the whole fragment (left) and of a 20 µm cube from its interior (right). (b) Orthogonal virtual slices (left: the three planes in 3D, within the 20 µm cube of (a)): XY perpendicular to the rotation axis of the measurement, XZ and YZ parallel to it. Dashed lines mark the volumes evaluated in Table S4, the whole fragment (envelope, orange) and its interior $\geq$ 6 µm below the surface (blue); thin lines mark the positions of the other two planes.

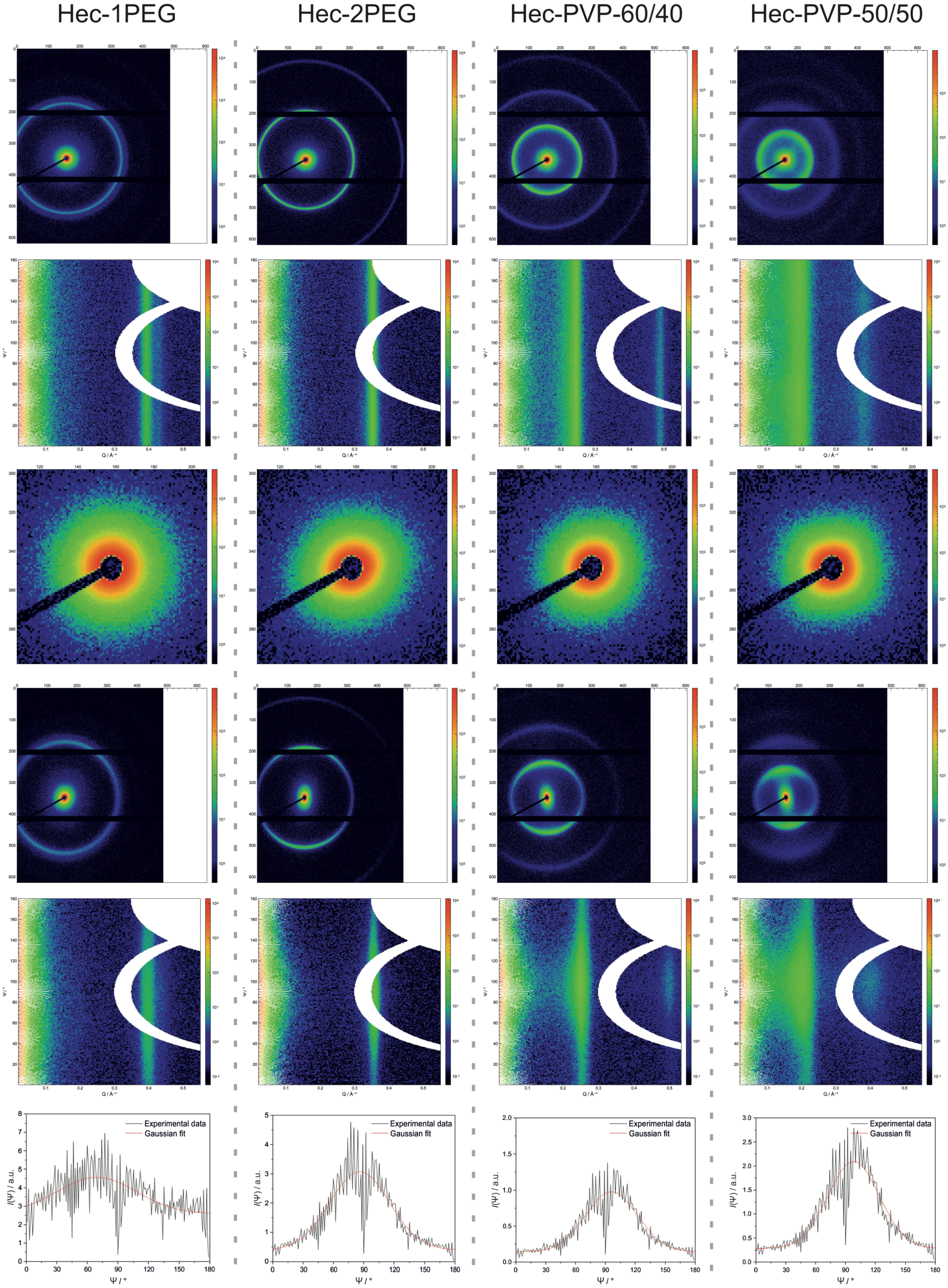

**Figure S8.** 2D (rows $1^{st}$, $3^{rd}$, and $4^{th}$ ) and polar representations (rows $2^{nd}$ and $5^{th}$ ) and azimuthal intensity distributions (row $6^{th}$ ) of the SAXS patterns of the investigated aerogels at a solid content of 2.5 wt%, measured with the incident beam parallel (z, $1^{st}$ – $3^{rd}$ rows) and perpendicular (y, rows $4^{th}$ – $6^{th}$ ) to the freezing direction. The low-$q$ region reflects the pore architecture, whereas the high-$q$ region contains information on the nanoscale layered hectorite-polymer assemblies and their characteristic interlayer spacing.

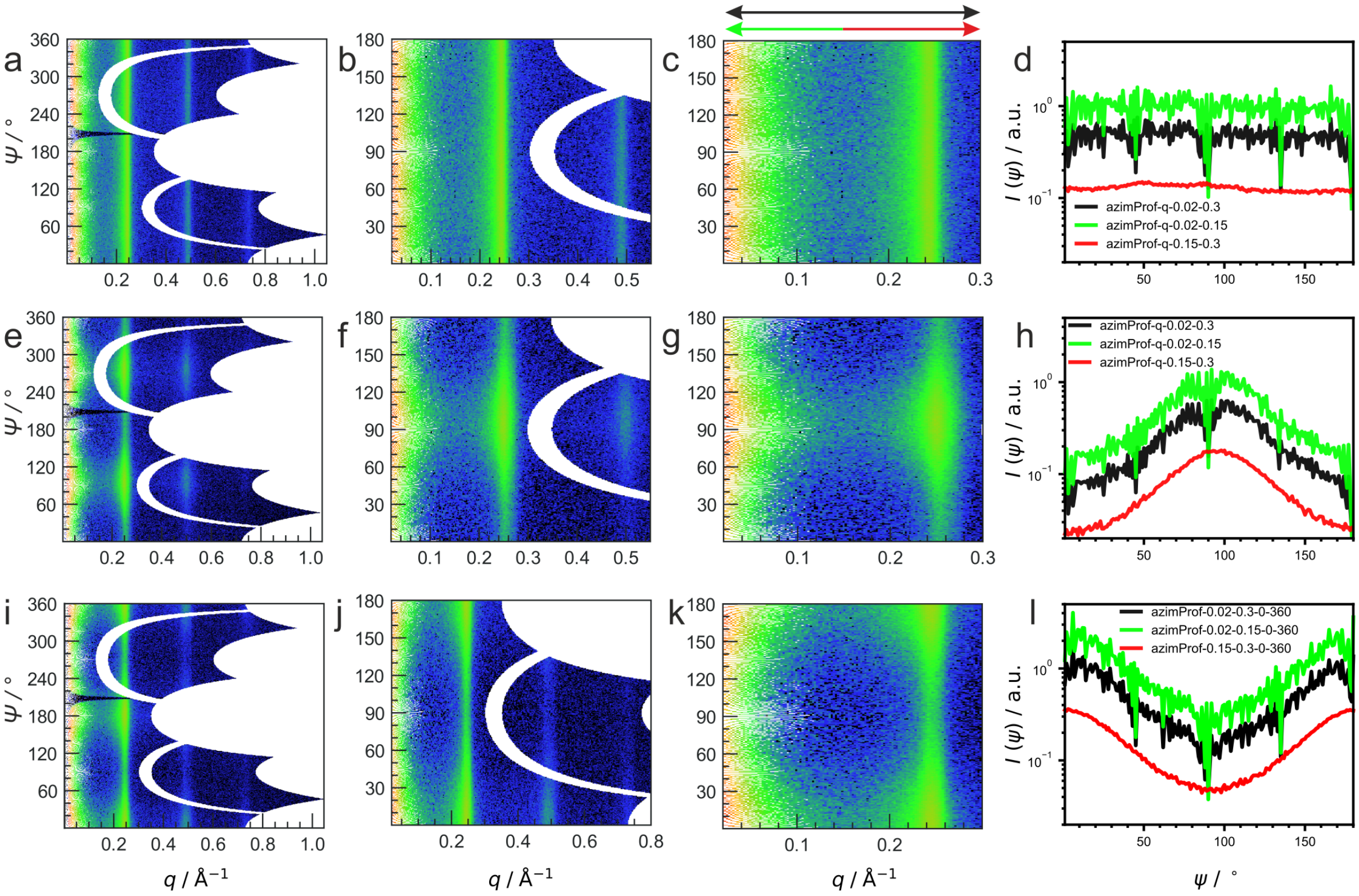

**Figure S9.** Polar representations of the SAXS patterns of Hec-PVP-60/40 aerogels (2.5 wt%) for different q-ranges and the corresponding azimuthal intensity profiles. Panels (a-d) correspond to measurements with the incident beam parallel to the freezing direction (z), while panels (e-h) and (i-l) correspond to measurements perpendicular to the freezing direction along the y and x directions, respectively, according to the geometry defined in Figure 3c. The evolution of the azimuthal intensity distribution with q reflects structural anisotropy from the pore architecture at low-$q$ to the layered hectorite-polymer assemblies at high-$q$.

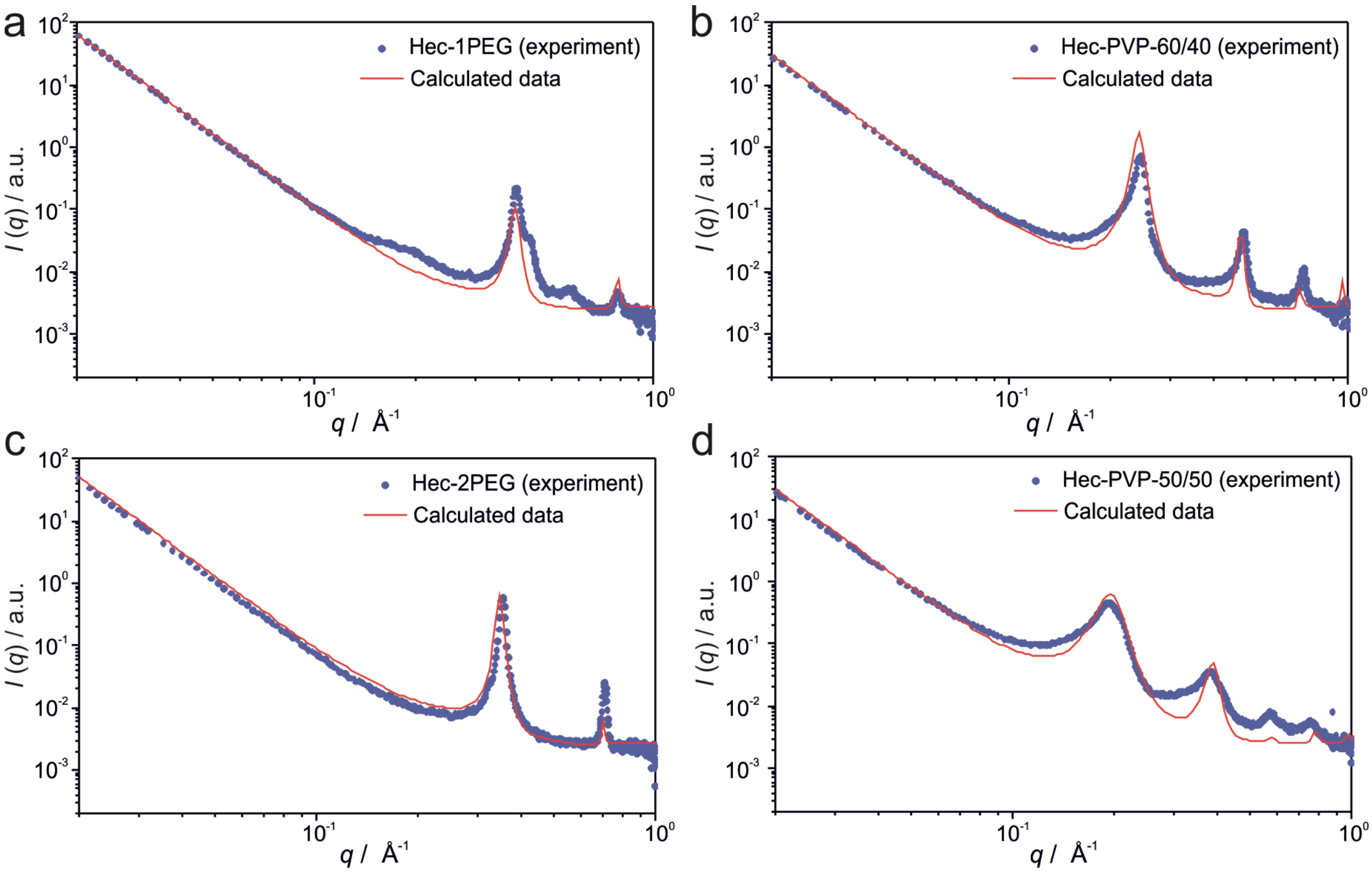

**Figure S10.** 1D SAXS intensity of the investigated aerogels, a) Hec-1PEG, b) Hec-PVP-60/50, c) Hec-2PEG, and d) Hec-PVP-50/50, at a solid content of 2.5 wt% with the incident beam aligned parallel to the freezing direction (ǁ). Theoretically calculated intensities were based on the lamellar stacked disks (dia. = 1 nm, size = 20 µm, Hec), with the interlayer spacing $d$ (00*l*, SAXS, see Table S5). Additionally, a $q^{-4}$ scaling factor was applied to account for the mesoscale nature of the aerogel. The deviations in Hec-1PEG likely result from the inhomogeneous swelling of the parent materials.

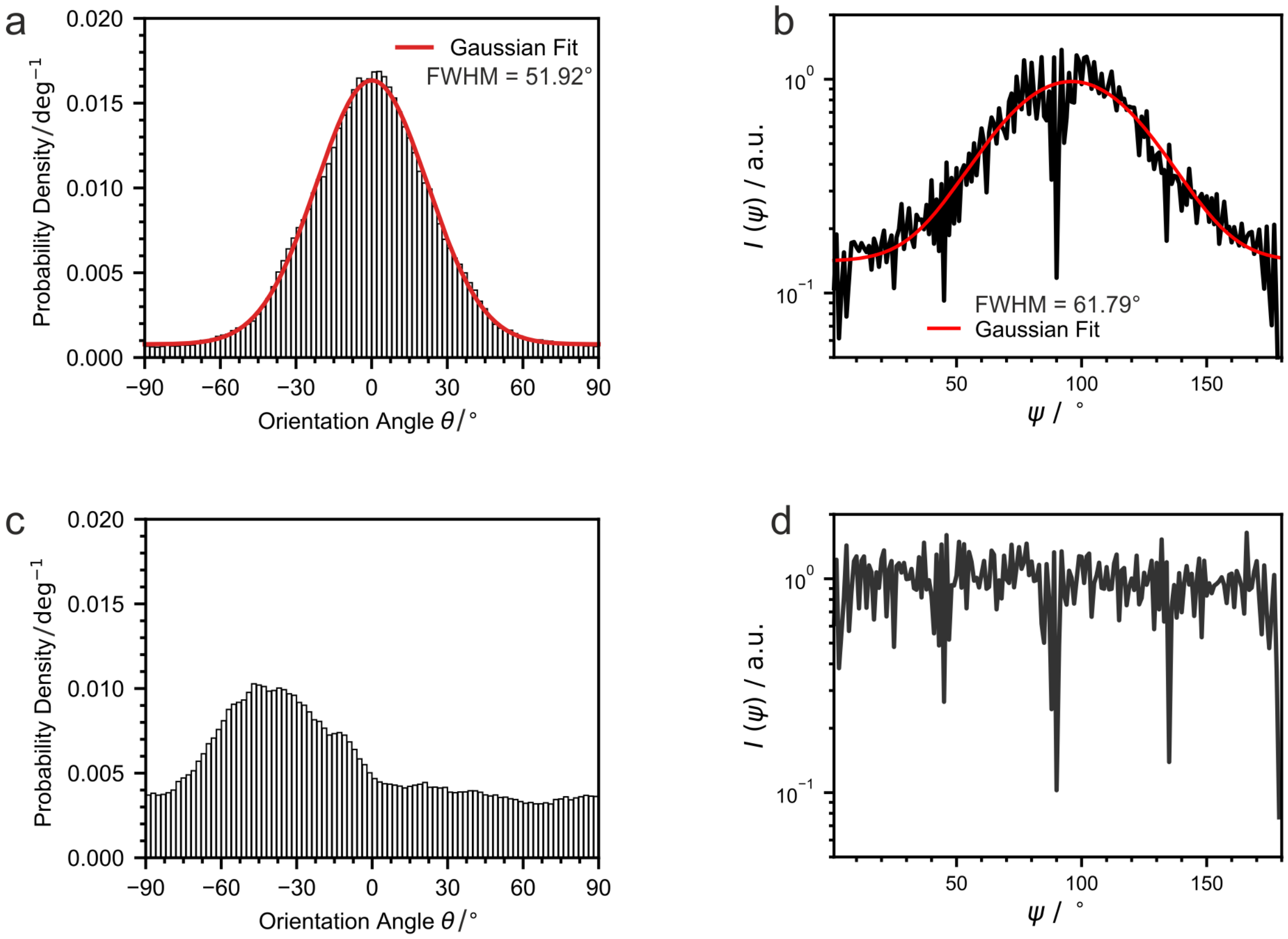

**Figure S11.** Comparison of orientation distributions determined by SEM and SAXS over a $q$-range of 0.02-0.3 Å$^{-1}$ for Hec-PVP-60/40 aerogels. (a,b) Measurements parallel to the freezing direction and (c,d) measurements perpendicular to the freezing direction. The similar behaviour in both techniques confirms the anisotropic structural organization in the aerogels.

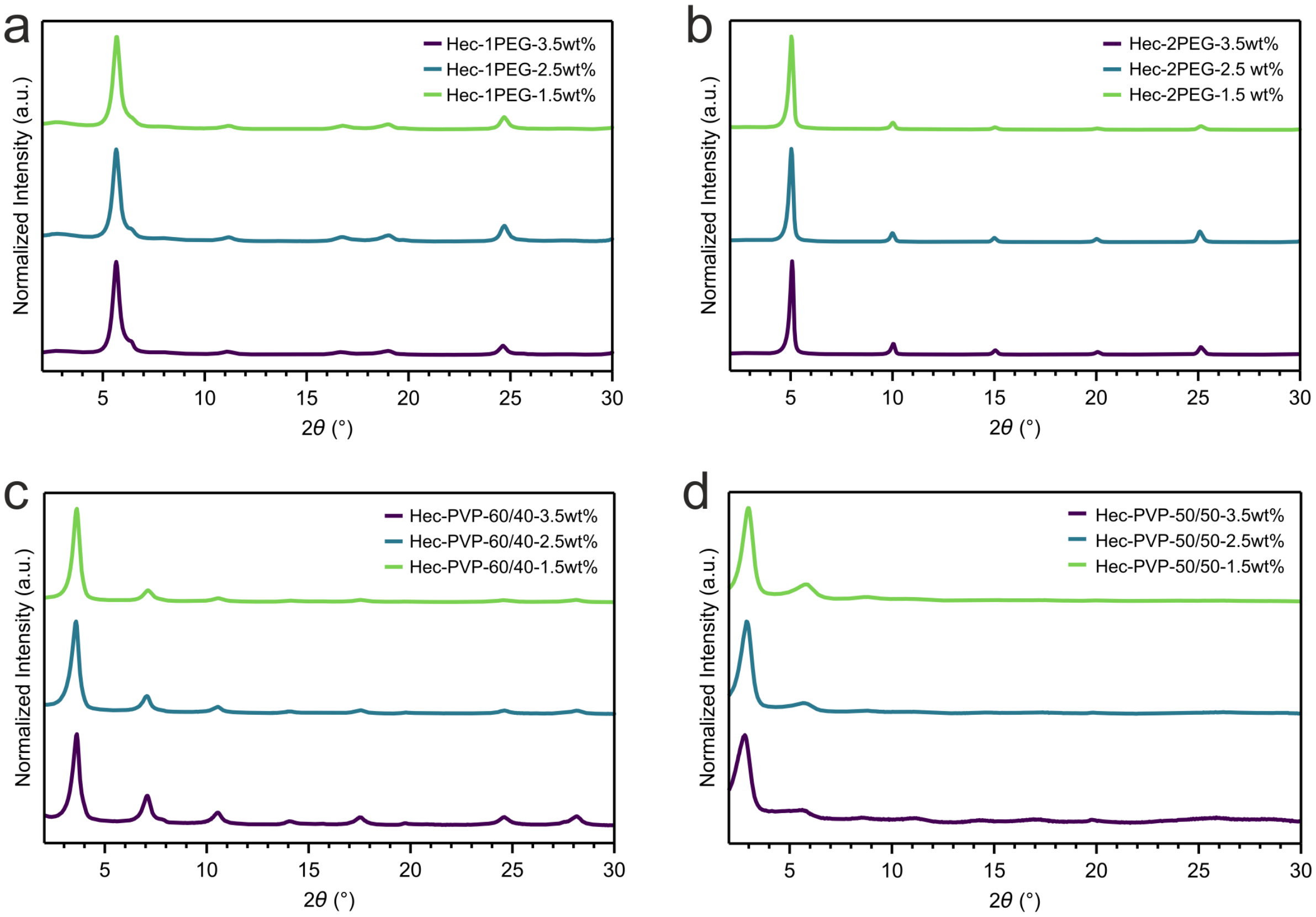

**Figure S12.** XRD patterns of the investigated pressed aerogel systems: (a) Hec-1PEG, (b) Hec-2PEG, (c) Hec-PVP-60/40, and (d) Hec-PVP-50/50, at different solid contents (1.5, 2.5, and 3.5 wt%), illustrating the basal reflections associated with the hectorite-polymer assemblies. The weak shoulder observed for Hec-1PEG (a) is attributed to inhomogeneous swelling of the parent material.

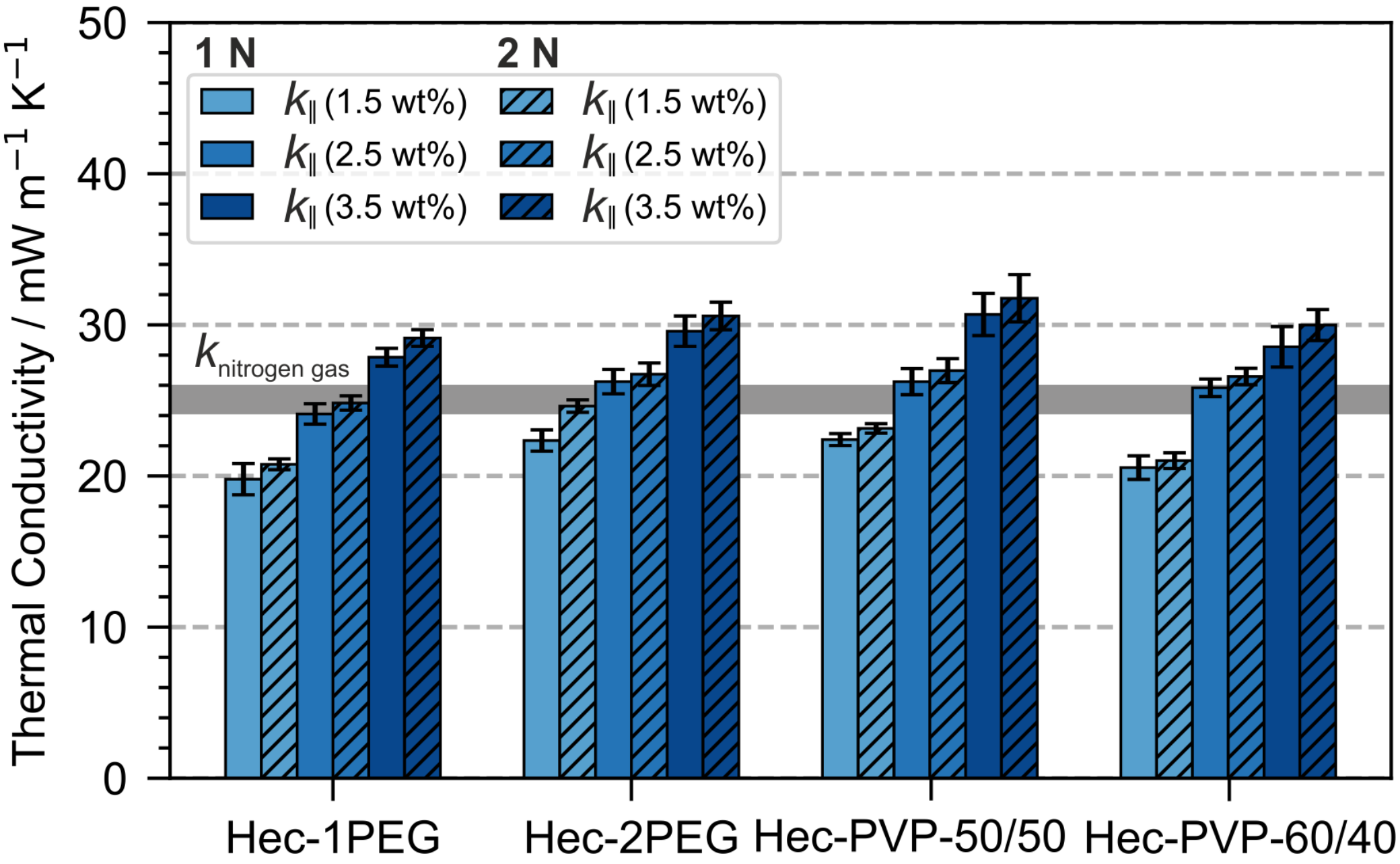

**Figure S13.** Comparison of thermal conductivity measurements of Hec-polymer aerogels performed using MTPS technique with contact forces of 1 and 2 N between sensor and aerogel surface. The solid gray line represents thermal conductivity of nitrogen gas under ambient conditions.

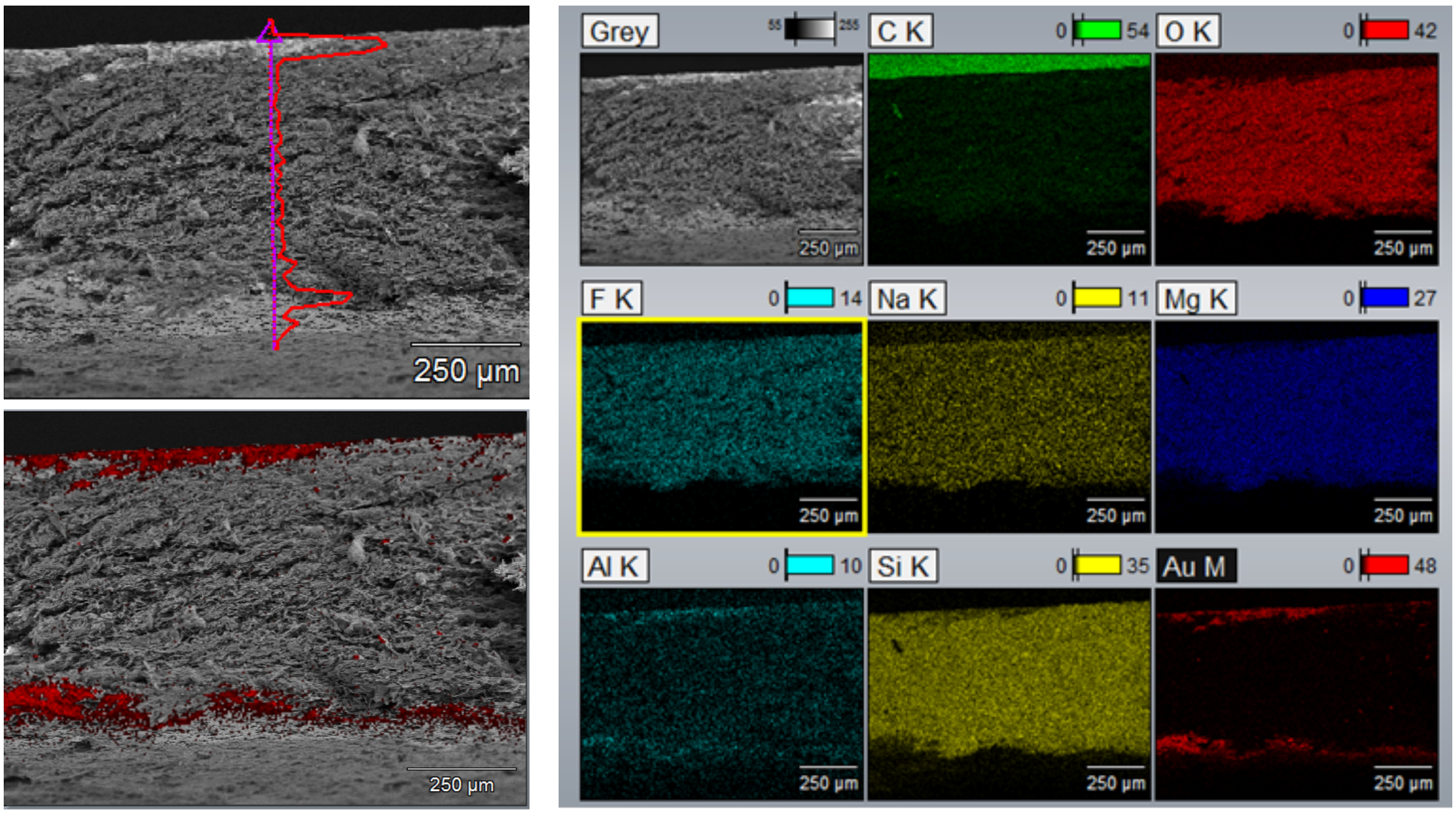

**Figure S14.** EDX analysis of the penetration depth of a thermally evaporated Au coating (100 nm Au on a 3 nm Cr adhesion layer) into the aerogel pore structure used for LFA measurements.

**Table S1.** Determination of aerogel porosity

| Sample | Apparent density ($\rho_{aerogel}$)(g/cm$^3$) | Thin film density ($\rho_{thinfilm}$) (g/cm$^3$)[14] | Solid volume fraction ($V_{\text{solid}}$) | Apparent porosity (%) |
| --- | --- | --- | --- | --- |
| Hec-1PEG | 0.02344 | 2.146 | 0.01092 | 98.91 |
| Hec-2PEG | 0.02508 | 2.016 | 0.01244 | 98.76 |
| Hec-PVP-60/40 | 0.02516 | 1.752 | 0.01436 | 98.56 |
| Hec-PVP-50/50 | 0.0256 | 1.659 | 0.01543 | 98.46 |

**Table S2.** Composition of the fabricated and investigated aerogels

| **Sample** | **Na-Hec vol%** | **Na-Hec wt%** | **PEG wt%** | **PVP wt%** | $C_p$ **(J** $g^{-1}$ $K^{-1}$**)**[14] |
| --- | --- | --- | --- | --- | --- |
| Pure hectorite | 100 | 100 | 0 | 0 | 0.89 |
| Hec-1PEG | 70 | 84 | 16 | 0 | 1.12 |
| Hec-2PEG | 54 | 73 | 27 | 0 | 1.27 |
| Hec-PVP-60/40 | 40 | 60 | 0 | 40 | 1.002 |
| Hec-PVP-50/50 | 31 | 50 | 0 | 50 | 1.04 |

**Table S3.** Acquisition, reconstruction and analysis parameters

| Parameter | µCT | Nano-CT |
| --- | --- | --- |
| Instrument | ZEISS Xradia Versa 620 | ZEISS Xradia 810 Ultra |
| Source | 40 kV, 3 W, no filter | Rotating Cr anode, 5.4 keV |
| Objective / contrast | 40×, binning 1 / absorption | Large field of view / Zernike phase contrast |
| Source–sample / sample–detector distance | 10.87 mm / 10.18 mm | – (fixed X-ray optics) |
| Projections / angular range | 1201 / 360° | 901 / 180° |
| Exposure per projection | 10 frames × 4 s | 1 frame × 65 s |
| Scan time | ≈ 13.3 h (plus two warm-up scans) | ≈ 16 h |
| Voxel size | 0.142 µm | 0.0637 µm |
| Reconstructed volume (voxels) | 1742 × 2020 × 1956 | 988 × 968 × 968 |
| Field of view | ≈ 247 × 287 × 278 $µm^3$ | ≈ 63 × 62 × 62 $µm^3$ |
| Reconstruction | FDK (ZEISS Scout-and-Scan Reconstructor) | SIRT, 100 iterations (in-house Python scripts, ASTRA Toolbox) |
| Segmentation | Median filter, global threshold (XamFlow) | Median filter (3 × 3 × 3), global threshold (in-house Python scripts) |
| Pore size | Local Augment diameter (XamFlow) | Local Augment diameter (in-house Python scripts) |
| Volumes evaluated | Full volume (inside the envelope); VOI: box of 57 × 67 × 96 $µm^3$ in the interior | Whole fragment (inside the envelope); interior: ≥ 6 µm below the fragment surface |
| Spatial resolution | FWHM of the mean wall profile (2D, 55 walls) | FWHM of the mean wall profile (3D, 4000 walls) |

**Table S4.** Apparent porosity and open pore size (Local Augment diameter, volume-weighted) of the evaluated volumes. Porosity from the bulk density: 98.6 % (Table S2)

| | **µCT, full volume** | **µCT, VOI** | **Nano-CT, whole fragment** | **Nano-CT, interior** |
| --- | --- | --- | --- | --- |
| Evaluated volume | inside the specimen envelope | 57 × 67 × 96 $µm^3$ box in the interior | inside the specimen envelope (38 370 $µm^3$) | ≥ 6 µm below the fragment surface (4 250 $µm^3$) |
| Apparent porosity | 90.1 % | 90.6 % | 79.2 % | 85.8 % |
| Mean pore size | 4.4 µm | 6.0 µm | 5.1 µm | 6.3 µm |
| D10 to D90 | 1.9–6.8 µm | 3.5–8.6 µm | 1.8–8.9 µm | 3.2–9.5 µm |

**Table S5.** Comparison of the interlayer spacing obtained by SAXS and XRD

| **Sample** | **SAXS** (Å) | **XRD** (Å) | **CV** from **XRD** (%) | **Literature** (Å)[14] |
| --- | --- | --- | --- | --- |
| Hec-1PEG | 16 ± 1 | 16 | 0.9 | 14 |
| Hec-2PEG | 18 ± 1 | 18 | 0.5 | 18 |
| Hec-PVP-60/40 | 26 ± 1 | 25 | 0.8 | 23 |
| Hec-PVP-50/50 | 32 ± 1 | 31 | 0.9 | 30 |